\documentclass{aa}  
\usepackage{xcolor}
\usepackage{natbib}
\bibpunct{(}{)}{;}{a}{}{,}
\usepackage{graphicx}
\usepackage{txfonts}
\usepackage{lipsum}
\usepackage{subcaption}         % necessary for continued figures, example in section 3
\usepackage{lscape}             % to rotate a single page table, example in appendix.
\usepackage{placeins}           % useful with \FloatBarrier, to keep 
\usepackage[normalem]{ulem}     % added to use \sout - can be removed at the end
\usepackage{multirow}

\begin{document}

   \title{Can p-modes reproduce the statistical properties of decayless kink oscillations?}

   \subtitle{I. Bayesian approach}

   \author{Sihui Zhong\inst{1,2} \corrauth{sihui.zhong@kuleuven.be}        
        \and I\~nigo Arregui\inst{3,4}\email{iarregui@iac.es}
        \and Tom Van Doorsselaere\inst{1}\email{tom.vandoorsselere@kuleuven.be}
        }

   \institute{Centre for mathematical Plasma Astrophysics, Department of Mathematics, KU Leuven, Leuven, BE-3001, Belgium
    \and Engineering Research Institute \lq\lq Ventspils International Radio Astronomy Centre (VIRAC)\rq\rq\ of Ventspils University of Applied Sciences, Inzenieru iela 101, Ventspils, LV-3601, Latvia
    \and Instituto de Astrof\'{\i}sica de Canarias, V\'ia L\'actea S/N, E-38205 Laguna, Tenerife, Spain
    \and Departmento de Astrof\'{\i}sica, Universidad de La Laguna, E-38206 Laguna, Tenerife, Spain}

   \date{Received Novermber 26, 2026}

  \abstract{
   
   {Decayless kink oscillations of solar coronal loops are omnipresent and play a vital role in coronal heating and magnetohydrodynamic (MHD) seismology. However, their driving mechanism remains debated. Solar p-modes are potential candidates due to their broadband frequency spectrum and their ubiquity.}
 
   {We investigate whether p-modes can reproduce the statistical properties of decayless kink oscillations obtained in observations.} 
  
   {We developed a low-dimensional model for p-mode-driven kink oscillations of coronal loops, incorporating loop properties and damping mechanisms. We utilised the Bayesian marginal likelihood to evaluate the statistical probability of different mode-predicted oscillation amplitudes across the full parameter space and applied Bayesian inference to test the model against observed event distributions.}
  
   {The model predicts a wedge-shaped distribution of amplitudes, where large values ($>100$ km) are statistically probable only within a narrow range of periods ($4-10$ min) corresponding to resonance with the broadband p-mode driver. At longer periods, the model favours significantly smaller amplitudes. The relationship between amplitude and driving period exhibits a clear localisation at approximately 5~min, while the loop length distribution shows a characteristic asymmetry with a steep gradient at small loop lengths and a narrowing credible interval for amplitude as length increases. Based on Bayesian evidence, we find that 47.5\% of events can be well reproduced by the p-mode-driven model. 
   }
  
   {The p-mode-driven model accounts for a significant portion, but not the entirety, of the observed decayless oscillation population. This suggests that either a combination of multiple mechanisms is responsible for the observed statistics or that an alternative driving process may provide a more universal explanation for the decayless regime.}
   }
   \keywords{Sun: atmosphere --
                Sun: corona --
                Sun: oscillations
               }

   \maketitle
\nolinenumbers

\section{Introduction}

Why the solar corona is hundreds of times hotter than the solar surface, the so-called coronal heating problem, remains a fundamental challenge in astrophysics \citep{2024ASSL..470.....J}.
Magnetohydrodynamic (MHD) waves, ubiquitous in the solar atmosphere, are primary agents for the transport and deposition of energy into the corona {\citep{2020SSRv..216..140V}. The identification of these waves in high-resolution observations since the late 1990s \citep[see e.g.][]{2020ARA&A..58..441N} has validated the MHD wave theory established by \citet{1975IGAFS..37....3Z} and \citet{1983SoPh...88..179E}. This synergy between theory and observation enables MHD coronal seismology, a technique that uses wave properties to probe the local plasma conditions \citep[e.g.][]{1984ApJ...279..857R,2024RvMPP...8...19N}.

Among waves, transverse kink waves are the most frequently observed ones. They are typically categorised into two regimes based on the evolution of displacement and velocity amplitudes. Decaying kink oscillations \citep{1999ApJ...520..880A,1999Sci...285..862N}, associated with impulsive eruptions, exhibit large displacements (>1\,Mm) and rapid damping. In contrast, decayless kink oscillations exhibit sub-resolution amplitudes (<1\,Mm) that are undamped and independent of eruptive activity \citep{2012ApJ...759..144T,2012ApJ...751L..27W}. Transitions between these regimes, from decaying to decayless and vice versa, have been observed in association with solar flares \citep{2013A&A...552A..57N}.
The physical reality of these low-amplitude oscillations has been rigorously confirmed. \citet{2013A&A...560A.107A} established their standing-mode nature through cross-correlation analysis. More recently, simultaneous observations from two spacecraft with parallel lines of sight (LoSs) ruled out instrumental artefacts \citep{2022MNRAS.516.5989Z}, while multi-perspective detections further validated their physical nature \citep{2023NatCo..14.5298Z}. A statistical survey indicates that decayless oscillations are ubiquitous in quiescent active regions \citep{2015A&A...583A.136A}, suggesting their potential use as a routine plasma diagnostic tool \citep{2019ApJ...884L..40A,2025Ge&Ae..65.1151N}.

Detecting these oscillations is challenging because their average amplitude ($\sim0.17$~Mm) is often below the pixel size of the Solar Dynamics Observatory (SDO)/Atmospheric Imaging Assembly (AIA). This difficulty was largely overcome with the use of the motion magnification (MM; \citealt{2016SoPh..291.3251A}) technique, which can linearly amplify displacements down to 0.01 pixels \citep{2021SoPh..296..135Z}. Utilising MM, \citet{2022MNRAS.513.1834Z} identified long-lasting oscillations sustaining over 30 cycles. The undamped nature of these waves implies the existence of a continuous energy supply able to balance the losses from damping mechanisms, such as resonant absorption {\citep{2002A&A...394L..39G} or turbulence \citep[e.g.][]{2019ApJ...870...55G}. The detected decayless oscillations exhibit similar amplitudes over a wide range of periods, implying that the kinetic energy of the oscillations increases with frequency. This has stimulated interest in short-period oscillations, particularly in the context of coronal heating. The launch of the high-resolution Extreme Ultraviolet Imager (EUI) on board the Solar Orbiter (SolO) has further motivated searches for such short-period oscillations \citep[e.g.][]{2023ApJ...946...36P,2023ApJ...944....8L}. Indeed, a recent statistical study by \citet{2024A&A...689A..16L} showed that the kinetic energy of decayless oscillations is inversely proportional to the oscillation period.

Several driving mechanisms have been proposed to explain this energy balance. 
A crucial candidate is the self-oscillatory mechanism, by which quasi-steady flows across the loop generate negative friction that compensates for the damping \citep{2016A&A...591L...5N}. Alternative drivers include random footpoint motions driven by photospheric convection, which produce loop eigenmodes \citep{2020A&A...633L...8A,2021SoPh..296..124R,2021MNRAS.501.3017R}. Other theories involve continuous periodic drivers that trigger resonant absorption and Kelvin-Helmholtz instability (KHi), jointly forming apparent periodic brightness variations \citep{2016ApJ...830L..22A}. Additionally, longitudinal flows along the loop generate centrifugal force, enabling vertical kink oscillations \citep{2017A&A...606A.120K,2024MNRAS.527.5741L}. 
\citet{2023NatCo..14.5298Z} suggest that the polarisation of motions is the key distinct feature for distinguishing between proposed excitation mechanisms. 
While self-oscillation predicts linear polarisation 
(and preferably horizontal when the quasi-steady flows are perpendicular to the loop plane), the randomly driven model suggests random polarisation, and the parallel flow-driven model results in vertical polarisation. 
Recent quadrature observations with two instruments detected linear polarisation of a decayless oscillation \citep{2023NatCo..14.5298Z}, favouring the self-oscillation scenario. This is further supported by numerical simulations showing that convection-driven decayless kink oscillations are all linearly polarised \citep{2026A&A...707A.159M}.

Solar p-modes are a compelling candidate for a periodic driver. Their broadband periodicity ($\sim5$~min) matches the wide range of detected kink periods, and their role in driving propagating transverse waves is well supported \citep[e.g.][]{2019NatAs...3..223M}. Thus, the potential role of p-modes in driving all kinds of kink oscillations remains a subject of interest.
As slow magnetoacoustic waves, p-modes may undergo mode conversion to fast or Alfv\'en waves at the equipartition layer where the acoustic and Alfv\'en speeds coincide \citep{2008SoPh..251..251C}. 
Numerical simulations show that p-modes can simultaneously excite both driven oscillations at the driving frequency and the natural loop eigenmodes in short loops \citep{2023ApJ...955...73G}. In their results, the driven waves are propagating, with sound speed and Alfv\'en speed for the longitudinal and transverse components, respectively.
Theory suggests that upward-propagating waves below the cut-off frequency are largely reflected at the transition region. Waves close to the cut-off frequency may be transmitted with a very low amplitude; for example, a 1.7\,mHz wave reaches an amplitude of 2~km s$^{-1}$ when reaching the corona \citep{2023A&A...672A.105P}. 
However, observations of decayless kink oscillations show that long-period events up to 30~min maintain displacement amplitudes similar to those of short-period events \citep{2023NatSR..1312963Z}.
This discrepancy raises the question of whether p-modes alone can account for the statistical distribution of observed properties of decayless oscillations.

This study aims to assess to what extent p-modes can explain the observed statistical properties of decayless kink oscillations. To this end, a low-dimensional p-mode-driven model for loop oscillations is developed, taking into account the loop properties and oscillation damping mechanisms. Using Bayesian statistics, we manage to predict the properties, especially the relationships between observables, of p-mode-driven transverse loop oscillations. Furthermore, applying Bayesian inference, we quantify the proportion of decayless oscillation events that can be explained by p-mode driving.

\section{Observational statistics}\label{sec:obs}
More than a decade of observations of decayless kink oscillations have enabled $\sim$ 322 events to be gathered, allowing us to analyse histograms of values for oscillation properties and to seek relationships among observables, as shown in Fig.~\ref{fig:obs}.
Here, we incorporated as many published events as possible and additionally included 3 unpublished events found by the first author {(see details in Appendix~\ref{appendix:osci})}. It is important to note that many of the claimed oscillations last fewer than 3 cycles and may merely reflect red noise rather than real (periodic) oscillations.

Figure~\ref{fig:obs}(a--d) shows that most of the measured displacement amplitudes $\xi_{\mathrm{obs}}$ are well below 1\,Mm, with an average of 0.184\,Mm and a median of 0.136\,Mm. The detected oscillation periods $P_{\mathrm{obs}}$ range from 10.8\,s to 50\,min, but 98\% of them are less than 10\,min and 10\% are below 30\,s. The velocity amplitude $V_{\rm{obs}}$, defined as $2\pi\xi_{\mathrm{obs}}/P_{\mathrm{obs}}$, varies from 0.6 to 119\,km s$^{-1}$, with an average of 13\,km s$^{-1}$ and a median of 6\,km s$^{-1}$.
Oscillations are detected in loops with lengths $L_{\mathrm{obs}}$ which are usually underestimated due to LoS effects, in a wide range of values from 3\,Mm to 736\,Mm. 

A search for empirical relationships among these measured properties results in the following patterns (see Fig.~\ref{fig:obs}(e--h)). As shown in panel (e), oscillations with different periods have a similar range of displacement amplitude, mostly less than 500\,km. Such a flat distribution may indicate that the oscillation amplitude is independent of period. 
A similar distribution is seen in $\xi_{\mathrm{obs}}$ as a function of loop lengths (see panel (h)). Consistent with its definition, $V_{\mathrm{obs}}$ is inversely proportional to the period. 
The distribution of $P_{\mathrm{obs}}$ with loop length shows two main branches, one displaying a linear scaling $P_{\mathrm{obs}}\propto L_{\mathrm{obs}}$ and another exhibiting a vertical strip corresponding to short lengths with periods within 10\,min.

It is worth emphasising that the large amount of short-period and short-loop oscillations may be due to observational selection bias. Thanks to the high-resolution SolO/EUI, several recent works have focused on transverse oscillations in short loops \citep[e.g.][]{2022MNRAS.516.5989Z,2023ApJ...946...36P,2023ApJ...944....8L}.
These oscillations have either high frequencies that roughly agree with the natural frequency, or periods of around 3\,--\,5 min \citep{2025ApJ...979....6S}, forming a distinct branch in the distribution of $\xi_{\mathrm{obs}}$ versus $L_{\mathrm{obs}}$ and $P_{\mathrm{obs}}$ versus $L_{\mathrm{obs}}$; see Fig.~\ref{fig:obs}(g--h). Whether this branch is of physical nature or an artefact due to undersampling \citep{2024A&A...690L...8L} is debated. 

\begin{figure*}[ht]
    \centering
    \includegraphics[width=\linewidth]{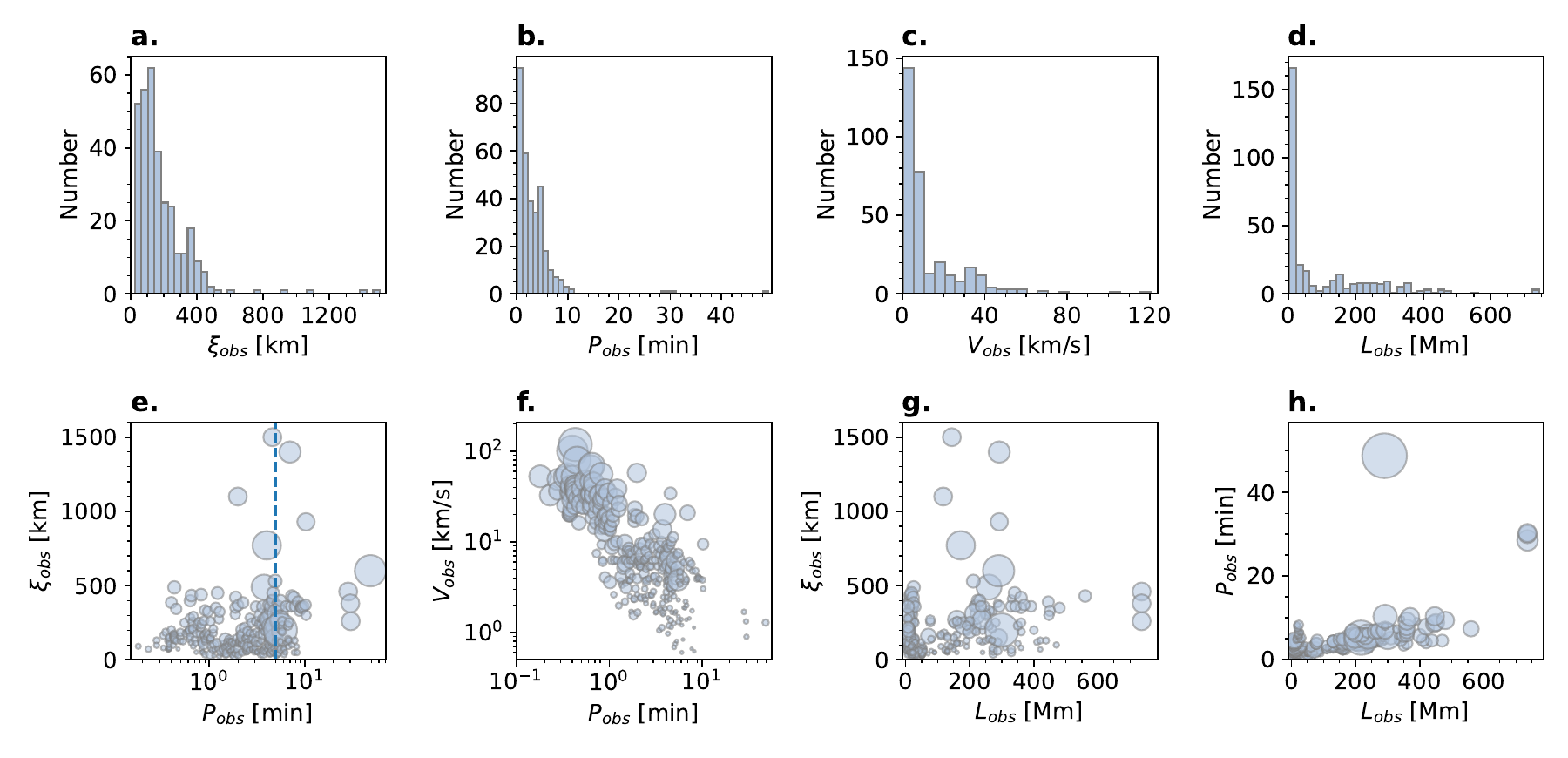}
    \caption{Histograms of observables (a--d) and empirical scaling of $\xi_{\mathrm{obs}}$ vs $P_{\mathrm{obs}}$ (e), $V_{\mathrm{obs}}$ vs $P_{\mathrm{obs}}$ (f), $\xi_{\mathrm{obs}}$ vs $L_{\mathrm{obs}}$ (g), and $P_{\mathrm{obs}}$ vs $L_{\mathrm{obs}}$ (h) for 322 small-amplitude transverse loop oscillations. The size of the marker in panels (e--h) represents the magnitude of error in the $y$ axis. The vertical line in panel (e) indicates 5 minutes.}
    \label{fig:obs}
\end{figure*}

\section{Model and methods}

If an external periodic force drives an oscillator, we expect the driven oscillation amplitude as a function of natural frequency to be a Lorentz profile. Following this logic, \citet{2016A&A...591L...5N} argued that transverse loop oscillations driven by regular photospheric oscillations, including 3-min sunspots oscillations or 5-min p-modes, should peak at around 3-5\,min on the $\xi$ versus $P$  and $V$ versus $P$ plot, which, however, does not agree with the flat (Fig.~\ref{fig:obs}(e)) and inverse proportional distributions (Fig.~\ref{fig:obs}(f)) from the observations. However, critics rebut this by arguing that p-modes have broadband frequencies, leading to the superposition of peaks at a range of frequencies, which can explain the flat distribution. 
Targeting this controversy, {this work considers a model for p-mode-driven loop oscillations and computes predictions for the amplitude of loop oscillations and its relationship with measurable properties, considering both the properties of the driver and the loop itself. Model predictions and observed properties are compared in the Bayesian framework using the marginal likelihood, which takes into account both the likelihood of the data given the model and the prior probability of the model parameters. }

\subsection{P-mode driven model}\label{sec:model}

Consider broadband p-modes continuously operating at the footpoint of a coronal loop. How do different loops respond to the driving is investigated. The case is simplified to a damped oscillator driven by a periodic force with broadband frequencies. The oscillator is set to be a straight cylindrical loop {with length $L$ and radius $R$ in Mm}.  The equilibrium is invariant in the longitudinal direction. The magnetic field, $B$, is parallel to the loop axis. {In the radial (transverse) direction, the density is} uniform inside ($\rho_i$) and outside ($\rho_e$). The transition from $\rho_i$ to $\rho_e$ is a continuous function, which enables resonant and turbulent damping. %The oscillating loop is damped by resonant absorption (and turbulence [will be added later]). 
We focus on the fundamental modes as they have maximum displacement compared to higher harmonics and are more easily identified in observations.

The time evolution of the displacement for a driven damped harmonic oscillator is mathematically described as 
\begin{equation}\label{eq:oscillator}
    \frac{d^2\xi}{dt^2} + 2\delta\omega_0 \frac{d\xi}{dt}+\omega_0^2\xi = \frac{F_d}{m}\sin(\omega_d t), 
\end{equation}
\noindent where $\xi$ is the displacement amplitude, $\delta$ is the damping coefficient, $\omega_0$ is the natural frequency of the oscillator and $\omega_d$ is the driving frequency. Here $m=\pi \rho_i R^2 L$} is the mass of the whole loop and $F_d$ is the driving force of p-modes. We set $F_d$ as a constant so that we can monitor the natural response of loops to the broadband driver. 

Our attention is focused on the dominant frequency that has higher power (greater amplitude). This is justified by the observational fact that only one period is detected in most loop oscillations. Here, we assume the driving frequency is dominant. 

Concerning the damping mechanism of transverse loop oscillations, we first consider that the oscillating loop is subject to linear resonant absorption (RA). 
The damping coefficient caused by RA \citep{2002A&A...394L..39G} is:
\begin{equation}\label{delta_ra}
    \delta_{\mathrm{RA}} =\frac{1}{\tau_{\mathrm{RA}}\omega} = \frac{1}{\frac{2}{\pi}\frac{R}{l}\frac{\rho_i+\rho_e}{\rho_i-\rho_e}P\omega} = \frac{1}{4}\frac{l}{R}\frac{\zeta-1}{\zeta+1},
\end{equation}  
\noindent where $\tau_{\mathrm{RA}}$ is the damping time, $\omega$ ($P$) is the oscillation frequency (period), the loop radius is taken as constant with the typical value of 1\,Mm, and $\zeta=\rho_i/\rho_e$ is the density contrast.  
The factor $2/\pi$ in the formula corresponds to a sinusoidal transverse density profile within a layer of width $l$ \citep[e.g.][]{2005A&A...441..361A}. A linear profile leads to a factor of $4/\pi^2$ \citep[e.g.][]{2008ApJ...676L..77A}.}

In addition to linear damping, nonlinear damping by turbulence is considered, as high-resolution MHD simulations show that even low-amplitude transverse oscillations can trigger KHi and turbulence \citep{2014ApJ...787L..22A,2019ApJ...870...55G,2019FrASS...6...38K}. The damping effect of nonlinear turbulence (NL) depends on amplitude. 
We adopt two formulations to describe the turbulence dynamics. One describes the turbulence as generated by the nonlinear cascade of high-order modes \citep{2021ApJ...910...58V}, and the corresponding damping coefficient is given by
\begin{equation}\label{delta_cascade}
    %\tau_{\mathrm{NL}} = 20\sqrt{\pi}\frac{P}{2\pi\xi/R}\frac{1+\zeta}{\zeta^2-2\zeta+97},\\
    \delta_{\mathrm{cascade}} = \frac{1}{\tau_{\mathrm{cascade}}\omega} = \frac{1}{20\sqrt{\pi}\frac{P}{2\pi\xi/R}\frac{1+\zeta}{\zeta^2-2\zeta+97}\frac{2\pi}{P}} = \frac{\xi}{R}\frac{\sqrt{\zeta^2-2\zeta+97}}{20\sqrt{\pi}\left(1+\zeta\right)}. 
\end{equation}

The other {leads to a turbulent flow} by KHi-induced mixing \citep{2020ApJ...897L..13H}, and the nonlinear KHi-induced damping term is given by 
\begin{equation}\label{delta_mixing}
    \delta_{\mathrm{mixing}} = \frac{1}{\tau_{\mathrm{mixing}}\omega} = \frac{V_{\rm{amp}}\frac{\sqrt{\rho_i}+\sqrt{\rho_e}}{\left(\rho_i\rho_e\right)^{1/4}}}{2R\omega}=\frac{\xi}{2R}\frac{\zeta^{1/4}}{\sqrt{\zeta}+1}.
\end{equation}
Let us check the specific values of different damping coefficients {in Eqs.~(\ref{delta_ra})--(\ref{delta_mixing})} for the oscillating loops with lengths from 100--300\,Mm, whose averaged displacement amplitude is 0.2603\,Mm, which is much smaller than $R=1$\,Mm. Taking 
$\zeta=5.0$ and $l/R=0.5$, $\xi/R=0.2603$, $\delta_{\mathrm{RA}}=0.083$ while $\delta_{\mathrm{cascade}}=0.013$, and $\delta_{\mathrm{mixing}}=0.060$. This yields $\delta_{\mathrm{RA}}\gg\delta_{\mathrm{NL}}$, in which case the nonlinear damping is weak in the decayless regime. Note here that the damping coefficient is dimensionless and quantifies the fractional damping per oscillation cycle, which is conceptually different from the energy damping density in the unit of ergs~cm$^{-3}$~s$^{-1}$. To get a stronger suppression of oscillation amplitude at the resonant peak and consequently amplitudes lower than 1\,Mm as observed, we select a strong nonlinear damping $\delta_{\mathrm{NL}}=\delta_{\mathrm{mixing}}$.

Let us set $$C=\frac{2R(\sqrt{\zeta}+1)}{\zeta^{1/4}};$$
\noindent thus,
\begin{equation}
    \delta = \delta_{\mathrm{RA}}+ \delta_{\mathrm{NL}}= \delta_{\mathrm{RA}}+\frac{\xi}{C}.
\end{equation}
For simplicity, we sum up the individual damping coefficients as the total coefficient, ignoring the possible interaction between RA and nonlinear damping \citep[e.g.][]{2019ApJ...870...55G}. This is further discussed in Section~\ref{sec:discussion}. 

We used equivalent linearisation to find an effective damping coefficient $\delta_{\mathrm{eff}}$ that dissipates the same energy per cycle as the nonlinear term 
$$\delta_{\mathrm{eff}}=\delta_{\mathrm{RA}}+\frac{4\xi}{3\pi C}.$$

After substituting $\delta$ with $\delta_{\rm{eff}}$ in Eq.~(\ref{eq:oscillator}), we derive the implicit solution of displacement $\xi(t)=\xi\sin{(\omega_dt-\phi)}$ at the steady stage, i.e. when the input and dissipation reach a balance:
\begin{align} \label{eq:amplitude}
    \xi &= \frac{F_d}{\pi R^2\rho_{i}L\sqrt{\left(\omega_0^2-\omega_d^2\right)^2+\left(2\omega_0\omega_d\left(\delta_{\mathrm{RA}}+\frac{4\xi}{3\pi C}\right)\right)^2}}\\
    &=\frac{L_0\zeta_0}{L\zeta}\frac{N}{\sqrt{\left(\omega_0^2-\omega_d^2\right)^2+\left(2\omega_0\omega_d\left(\delta_{\mathrm{RA}}+\frac{4\xi}{3\pi C}\right)\right)^2}} \label{eq:amplitude2},
\end{align}
\noindent where $N$ is a constant defined with user-defined normalisation factors $\zeta_0,L_0$ according to observations:
\begin{equation}\label{eq:N}
    N= \frac{F_d}{\pi R^2\rho_0L_0}=\frac{F_d}{\pi R^2\zeta_0L_0},
\end{equation}
\noindent where $\zeta_0=\rho_0/\rho_e=\rho_0$ as they are both defined in the unit of $\rho_e$. We set the constant $N$ by matching the observed average displacement. For an oscillating loop with lengths from $100-300$~Mm (with an average of 203.1~Mm), the average displacement is 260.3\,km. Assuming the loop oscillation happens at the resonance peak $\omega_0=\omega_d$ with density contrast of 5.0 and transition layer width $l/R=0.5$, the input of parameters set $L=203.1$\,[Mm], $\zeta_0=5.0, l/R=0.5,\xi=0.2603$\,[Mm] into the Eq.~(\ref{eq:amplitude}) inversely gives $N=2.49\times10^{-5}$.

\begin{figure*}[htbp]
    \centering
    \includegraphics[width=\linewidth]{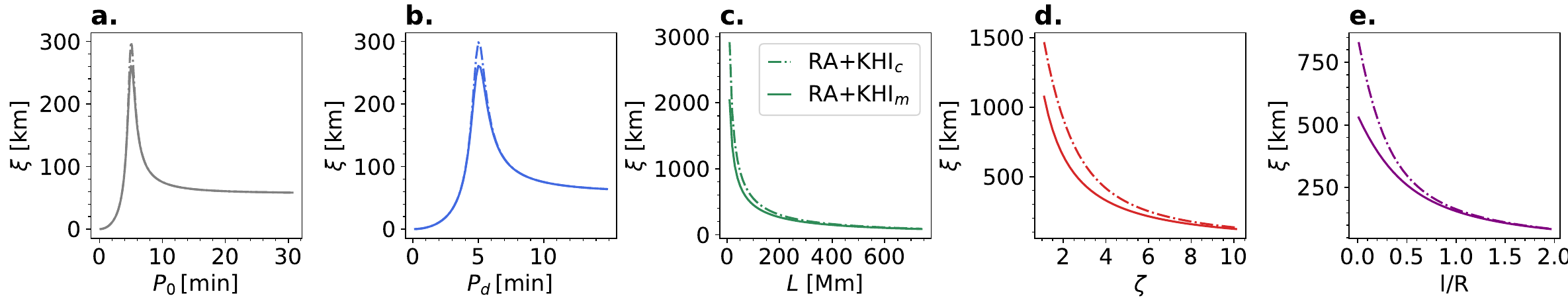}
    \caption{Damping effects of five parameters in the model. The solid curves correspond to damping by resonant absorption and mixing, while the dash-dotted curves mark the combination of resonant absorption and nonlinear cascade.}
    \label{fig:effect}
\end{figure*}

According to Eq.~(\ref{eq:amplitude2}--\ref{eq:N}), the oscillation amplitude depends on five parameters: $P_0 (\omega_0),P_d (\omega_d),L,\zeta,l/R$. As demonstrated in Fig.~\ref{fig:effect}, $P_0$ and $P_d$ determine the resonance with a Lorentz form. 
No matter what damping coefficient (linear or nonlinear) is included, when far from resonance, the amplitude remains the same, %$$\xi=\frac{F/m}{|\omega_0^2-\omega_d^2|},$$
as the damping term disappears from the expression. 
The loop length $L$ inversely scales with $\xi$, and it only affects the prefactor on the RHS of Eq.~(\ref{eq:amplitude}). Also, $\zeta$ and $l/R$ are inversely proportional to $\xi$, but the former affects both the damping and mass, while the latter only affects the damping coefficient. 

\subsection{Bayesian method}\label{sec:Bayesian}

This study uses Bayesian methods to predict probability distributions of observables in the proposed model, perform statistical inference of observational events and estimate consistency between data and model predictions. 
In the Bayesian framework, for a model, $M$, with free parameters, $\theta$, the prior knowledge on parameter values is quantified by the probability density function (PDF), $p(\theta|M)$, and how well the model $M$ explains observed data $\mathcal{D}$ is measured by the likelihood function $P(\mathcal{D}|\theta,M)$ (or $\mathcal{L(\theta})$), which is usually taken as a multi-variate Gaussian \citep[see e.g.][]{2018AdSpR..61..655A}. Given the data, the conditional probability of $\theta$, called posterior probability $p(\theta|\mathcal{D})$, is updated via 
\begin{equation}\label{eq:posterior}    
   p(\theta|\mathcal{D})=\frac{P(\mathcal{D}|\theta,M)p(\theta|M)}{P(\mathcal{D}|M)},
\end{equation}
\noindent where $p(\mathcal{D}|M)$ is the Bayesian evidence. The posterior probability distribution enables a rigorous quantification of parameter uncertainty and model degeneracies. 
The denominator in Eq.~(\ref{eq:posterior}) is the Bayesian evidence, also named marginal likelihood. It is the integral of the joint likelihood over the full parameter space of the model given the data: 
\begin{equation}\label{eq:ml}
    P(\mathcal{D}|M) = \int P(\mathcal{D}|\theta,M)p(\theta|M) \mathrm{d}\theta.
\end{equation}
The marginal likelihood is a measure of the quality of the model \citep{gregory05} and of the consistency between the model and data \citep{FarrellLewandowsky2018}. It examines how well the data are predicted by the assumed model. The integral in Eq.~(\ref{eq:ml}) involves the likelihood function (how well the model explains the given data as a function of the parameter vector) weighted by the prior distribution (how plausible different parameter values are before considering the data). Integration over the full parameter space gives a measure of the global plausibility or evidence of the model in terms of its predictive accuracy for observed data.

Another way to approximate the Bayesian evidence $p(\mathcal{D}|M)\equiv\mathcal{L}(M)$ uses the product of the maximum likelihood $\mathcal{L}(\hat\theta)$ and Occam factor $\Omega_\theta$ \citep{gregory05}:
\begin{equation}
    \mathcal{L}(M)\sim\mathcal{L}(\hat{\theta})\Omega_\theta =\mathcal{L}(\hat{\theta})\frac{\delta\theta}{\Delta\theta}, 
\end{equation}
\noindent where $\hat\theta$ is the parameter set corresponding to the maximum likelihood. The maximum likelihood represents the best-fit likelihood, while the Occam factor is the ratio of posterior volume $\delta\theta$ to the prior volume $\Delta\theta$, penalising the model complexity by down-weighting the proportion of parameter space that is ruled out by the data (see e.g. \citealt{1992AmSci..80...64J}, and Chapter 28 in \citealt{Mackay2003}). Therefore, this formulation of the Bayesian evidence balances goodness of fit against model complexity. A model with too many free parameters is penalised unless the data genuinely constrain those additional parameters. {In other words, unless there is sufficient evidence in the likelihood.} 
Since the Occam factor typically ranges from 0 to 1,  $\mathcal{L}(M)>1$ means the fit quality offsets the Occam penalty, and $\mathcal{L}(M)<1$ indicates the likelihood does not provide sufficient evidence to compensate for the unexplained parameter space. This criterion measures whether the improvement in fit of a more complex model outweighs the penalty for departing from parsimony, i.e. whether the data genuinely warrant the additional free parameters. 

In this work,  $\theta=[P_0,P_d,L,\zeta,l/R,B]$ in the context of the p-mode-driven model. Here, $B$ is included as it determines the kink speed and hence relates to the ideal loop length for a given natural frequency, which contributes to the marginal likelihood (see more details in Section~\ref{sec:prediction}). We take the likelihood function to be a Gaussian, and use the marginal likelihood on a 2D plane of selected parameters to predict the observable scalings, as it reveals the dependence between model parameters. To examine how well the model explains the observed oscillations, we first use Bayesian inference to get the posterior probability of unknown parameters, and then perform posterior predictive checks and quantify the model goodness among observed events with marginal likelihood $\mathcal{L}(M_p)$.

\section{Model prediction}\label{sec:prediction}

To predict distributions of $\xi$ as a function of multiple parameters using Bayesian analysis, we first set up their prior probability with reasonable ranges (see Table~\ref{tab:pars}). The priors serve as weights for the likelihood. 
{The kink eigenfrequency depends on the length of the oscillating loop and on its density contrast. Observed coronal loops span a wide range of lengths \citep{2019ApJS..241...31N} and densities \citep{2003ApJ...598.1375A,2019ApJ...884L..40A}, and within these ranges no particular value is strongly preferred. We therefore assign uniform priors to $P_0$, $\zeta$ and $l/R$, with $P_0 \in [10, 1850]$\,s,
$\zeta \in [1.1, 10.1]$ and $l/R \in [0, 2]$.
Although the expression for resonant damping (Eq.~\eqref{delta_ra}) is derived under the thin-boundary approximation ($l/R \ll 1$), it remains a reasonable approximation for thick boundaries. The damping rate given by the thin-tube, thin-boundary (TTTB) approximation differs from numerical results by at most about 25\% \citep{2004A&A...424.1065V}. This justifies extending the prior on $l/R$ to the full range from 0 to 2.}

\begin{figure*}[htbp]
    \centering
    \includegraphics[width=\linewidth]{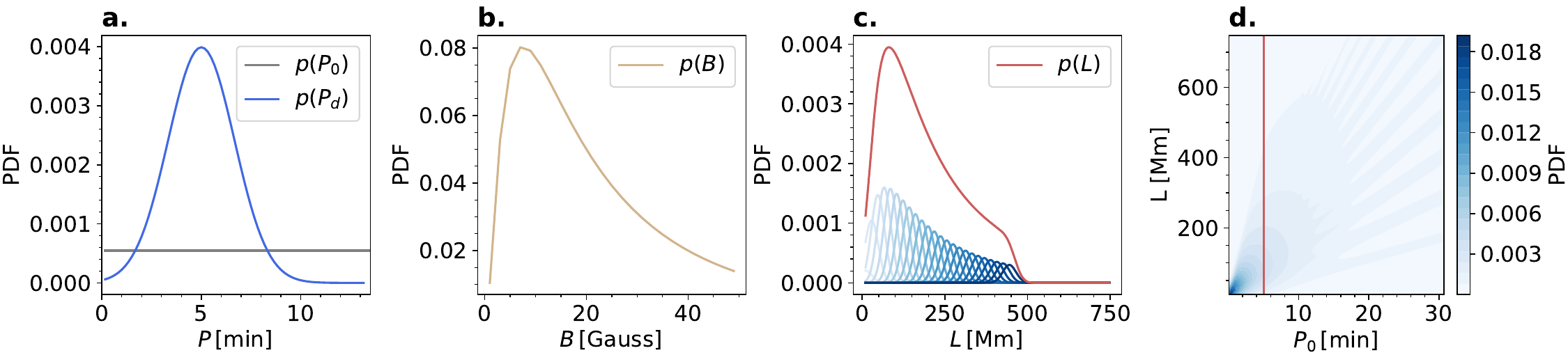}
    \caption{Prior probability density function (PDF) of parameters in the p-mode-driven model. Panels (a-b): Priors of natural period $P_0$ and driving period $P_d$ (a), magnetic field strength $B$ (b). Panel (c): Example prior of loop length $L$ (red) given $P_0=300$\,s and $\zeta=3$, which is a weighted average of different $B$. Panel (d): 2D prior distribution of $L$ dependent on $P_0$ when $\zeta=3$.}
    \label{fig:priors}
\end{figure*}

Observations show that solar p-modes (acoustic waves) have a broadband power spectrum with a Gaussian envelope peaking at periods of about 300\,s \citep[e.g.][]{1979Natur.282..591C,1996Sci...272.1284H}. Such a spectrum can be reproduced in two ways: (i) a Gaussian prior on $P_d$ with a constant $F_d$, or (ii) a uniform prior on $P_d$ with $F_d$ given by a Gaussian function of $P_d$. Here we adopt approach (i), and the results obtained with approach (ii) are presented in Appendix~\ref{appendix:1}. Accordingly, the prior on $P_d$ is a Gaussian centred at 300\,s with a full width at half maximum (FWHM) of 1\,mHz, truncated to the range 30--800\,s (Fig.~\ref{fig:priors}a).

\begin{table*}[htbp]
    \caption{Effect, unit, value range, and prior probability of free parameters in the p-mode-driven model.}
    \label{tab:pars}
    \centering
    \begin{tabular}{cccccc}
    \hline\hline
       Parameters  & effect & unit & range & gridsize & prior\\
       \hline
        $P_0$ & resonance & seconds & [10,1850] & 10 & uniform \\
        \hline
        $P_d$ & resonance & seconds & [30,800] & 10& Gaussian \\
        \hline
        $L$ & prefactor & Mm & [10,750] & 10& Gaussian \\
        \hline
        $\zeta$ & prefactor \& resonance & -- & [1.1,10] & 1 & uniform \\
        \hline
        $l/R$ & resonance & -- & [0,2] & 0.1 & uniform \\
        \hline
        $B$ & prior & Gauss & [2,50] & 2 & log-normal \\
        \hline
    \end{tabular}
\end{table*}

Note that some parameters in the model are correlated based on the following assumptions.
Assuming decayless kink oscillations are in standing modes, the loop length scales with the natural frequency, the prior of $L$ should be related to $\omega_0(P_0)$. In other words, for a given eigenfrequency, $L$ lies in a finite range. We assign a Gaussian prior probability to $L$:  
\begin{equation}
    P(L|\omega_0) = \frac{1}{\sqrt{2\pi\sigma_L^2}}\exp\left(-\frac{\left(L-\frac{\pi C_k}{\omega_0}\right)^2}{2\sigma_L^2}\right),
\end{equation}
\noindent where $\sigma_L=20$\,Mm and the kink speed $C_k$ is defined by
\begin{equation}
    C_k = \frac{B}{\sqrt{\mu_0\rho_i}}\sqrt{\frac{2}{1+\rho_e/\rho_i}}=B\sqrt{\frac{2}{\mu_0(\rho_i+\rho_e)}},
\end{equation} 
\noindent where $\mu_0$ is the magnetic permeability with a value of $4\times10^{-7}$\,H/m. Here, the magnetic field strength $B$ is a free parameter and is assigned a log-normal prior within $2-50$\,Gauss, see Fig.~\ref{fig:priors}(b). An example of priors of $L$ at $\zeta=3.0$ (with $\rho_e=10^{-12}$\,kg\,m$^{-3}$) and $P_0=5.0$\,min is indicated as the red curve in Fig.~\ref{fig:priors}(c), it is an average weighted by the priors of $B$. The whole prior of $L$ as a function of $P_0$ is shown in Fig.~\ref{fig:priors}(d) for the case of $\zeta=3$. 

\begin{figure}[htbp]
    \centering
    \includegraphics[width=\linewidth]{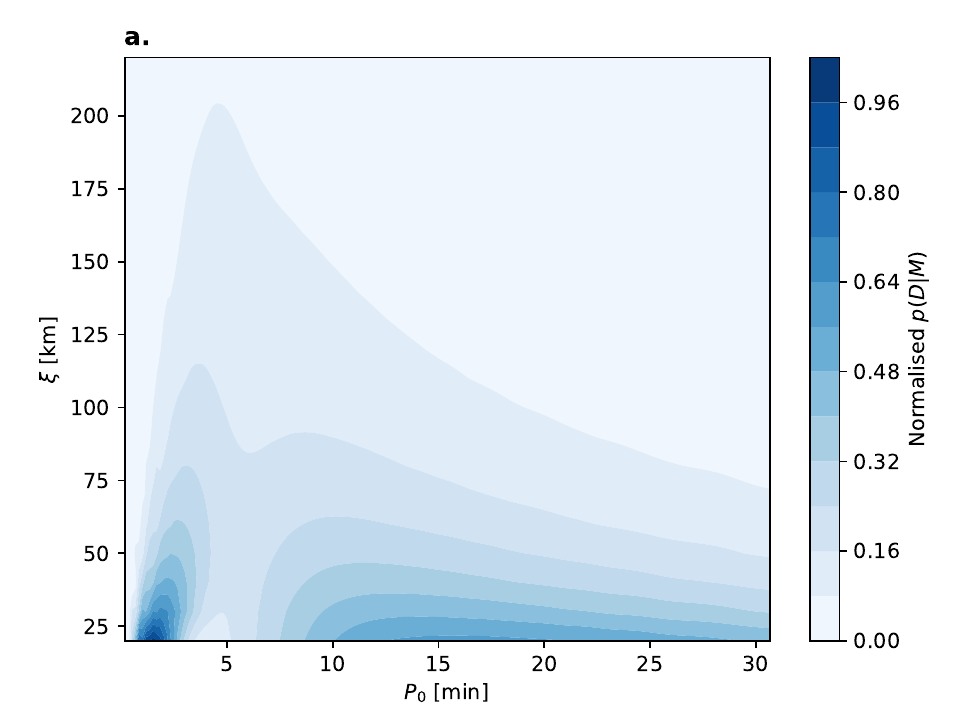}
    \includegraphics[width=\linewidth]{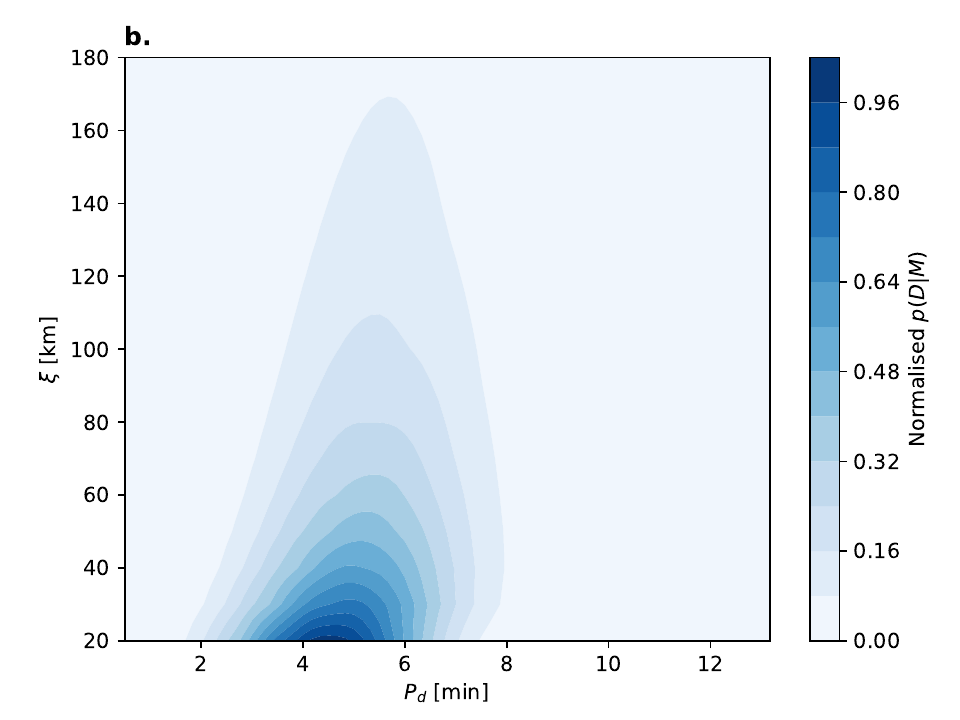}
    \includegraphics[width=\linewidth]{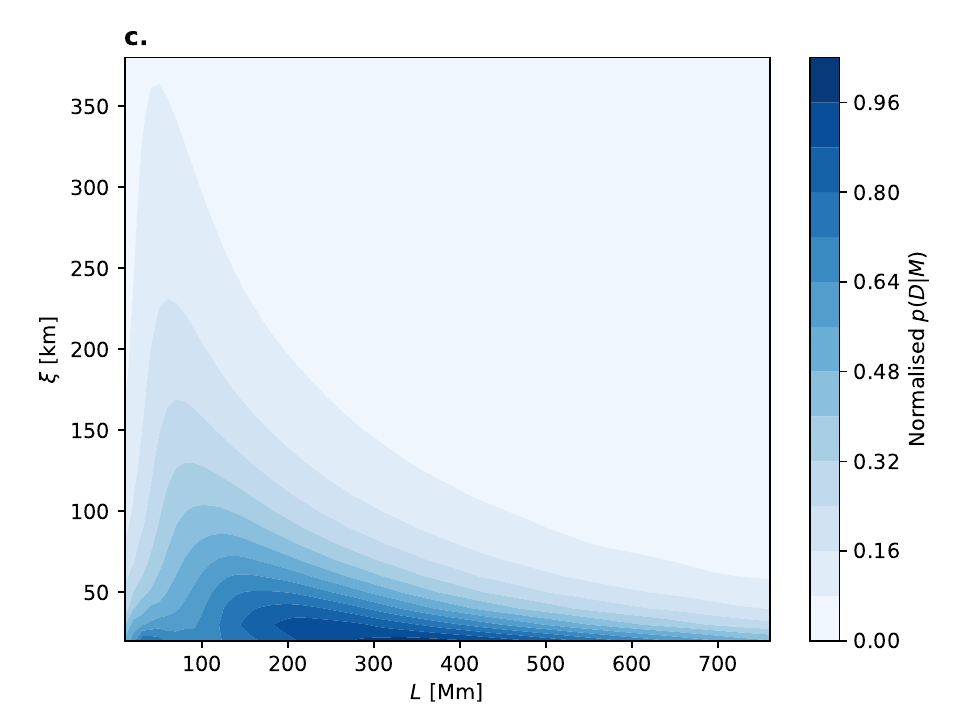}
    \caption{Marginal likelihood $p(\mathcal{D}|M)$ on the plane of $\xi-P_0$ (a), $\xi-P_d$ (b), $\xi-L$ (c). All maps are normalised by the maxima to 1.  
    }
    \label{fig:marginal_likelihood}
\end{figure}

After setting up the priors and ranges for 6 parameters (see Table~\ref{tab:pars}), we calculate the model-predicted amplitude in the parameter space. According to the observed range of oscillation displacement amplitude, we set $\xi\in[20,1510]$\,km. Then we numerically integrate the product of the Gaussian likelihood and prior probability over the parameter space, excluding $\xi$ and $P_0$ to get the marginal likelihood on the 2D plane, with $P_0$ on the $x$ axis and $\xi$ on the $y$ axis (Fig.~\ref{fig:marginal_likelihood}(a)). 
Similar procedures are applied by retaining $(\xi,P_d)$ and $(\xi,L)$, yielding the marginal likelihood on the plane of  $\xi$ versus $P_d$ (Fig.~\ref{fig:marginal_likelihood}(b)), and $\xi$ versus $L$ (Fig.~\ref{fig:marginal_likelihood}(c)), respectively.

The marginal likelihood serves as evidence for integrated support to explain the oscillation amplitude at a certain natural period, or driving period, or loop length, averaged over effects from the remaining parameters. The higher value indicates {a higher global plausibility or evidence of the model in predicting a particular combination in the 2D planes of observables such as those in Fig.~\ref{fig:marginal_likelihood}}. 
As shown in Fig.~\ref{fig:marginal_likelihood}(a),  the marginal likelihood distribution exhibits a wedge-shaped morphology, with a primary peak at $P_0<3$\,min and $\xi<30$\,km, and a secondary broader local maximum appears around $P_0\approx15$\,min. This is because of the void caused by the 5-min broadband resonance. In particular, higher values of $\xi$, for example $>100$ \,km are only statistically probable within a very narrow range of short periods ($P_0\approx4-10$\,min, whereas at longer periods, the model favours significantly smaller amplitudes.
Why is the most likely $\xi$ lower than 150 km? Due to resonance and weak damping, setting the resonance peak at $\xi_0=260.3$\,km, the predicted amplitude values below 100\,km and $100-200$\,km account for 70.6\% and 15.1\% of the total, respectively, based on the given priors. The relative probability calculation via integration sums these numbers. 
In addition, the minor dip at around 5~min is because the number of $\xi<100$\,km at $P_0=5$min is less than that at other periods, as it has greater values of $\xi$ due to resonance with the broadband driver.

The dependence between $\xi$ and $P_d$ (Fig.~\ref{fig:marginal_likelihood}(b)) shows a clear localisation at around 5\,min with a Gaussian-like shape with slight asymmetry. The maximum likelihood is located at $P_d\approx5$\,min and the minimum $\xi$, and the evidence contour of $P_d$ narrows as $\xi$ increases. If overtones are included in the model, they may lead to secondary minor peaks at short periods.
In Fig.~\ref{fig:marginal_likelihood}(c), the distribution exhibits a characteristic asymmetry, with a steep gradient at small $L$ and a long tail extending towards larger loop lengths. The parameter space is effectively constrained by a curvilinear boundary, where the credible interval for $\xi$ narrows significantly as $L$ increases beyond the peak density.
(Note that the nearly white area is not exactly zero. Increasing the levels of contours, one can see that they are following the same pattern as the revealed one.)

To sum up, the marginal likelihood map measures the evidence for the p-mode-driven model with the 2D data, i.e. a combination of amplitude and the selected parameters. The maximum amplitude above a certain evidence level appears around 5\,min, i.e. the resonance peak, and far from resonance (longer periods $>10$\,min, longer loops$>250$\,Mm), the chance of a small amplitude is relatively higher.

\section{Bayesian inference and model agreement}\label{sec:goodness}

Assuming that the observed data agree with the p-mode-driven model, we fit the data ($P_{\mathrm{obs}},\xi_{\mathrm{obs}},L_{\mathrm{obs}}$) with the model, and infer the posterior PDF of the model parameters ($P_0,\zeta,l/R,B$) using Bayesian inference via numerical calculation. 
According to Eq.~(\ref{eq:oscillator}), after a transition time of {$\sim 1/(\delta\omega_0)$}, the oscillation reaches a steady state in which the observed signal is dominated by the driving frequency, whereas the natural frequency does not manifest in the observed signal. We therefore identify $P_{\mathrm{obs}}$ as $P_d$, $L_{\mathrm{obs}}$ as the loop length, and use the observed oscillation amplitude $\xi_{\mathrm{obs}}$ as the known parameter of the model. The posterior distribution is evaluated from Eq.~(\ref{eq:posterior}) on a discrete four-dimensional parameter grid ($P_0,\zeta,l/R,B$). The calculation is implemented through nested loops over all parameter combinations, followed by numerical integration over the grid. Similar to setting $p(L)$ as a function of $P_0$ and $B$ as described in Section~\ref{sec:prediction}, the prior PDF of $P_0$ is assumed to be Gaussian and centred on the fundamental kink-mode period, i.e. $2L/C_k$ where $C_k$ depends on $B$. The prior distribution of $B$ is adopted from Table~\ref{tab:pars}. A standard deviation of 30\,s is assigned to the prior on $P_0$, thereby restricting the value close to the expected fundamental period. 

\begin{figure*}[htbp]
    \centering
    \includegraphics[width=0.98\linewidth]{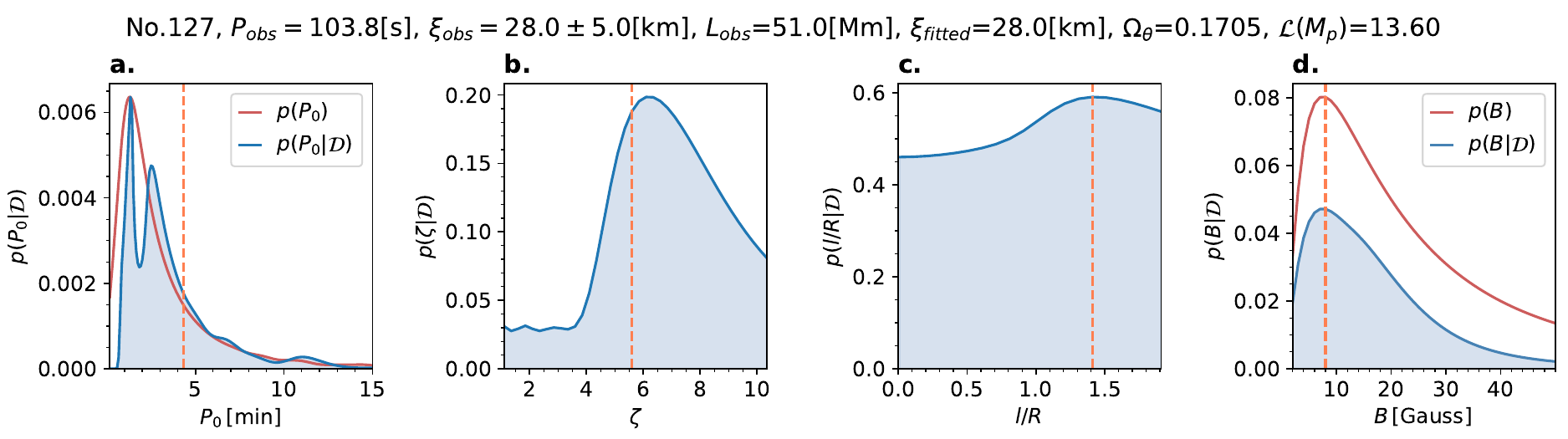}
    \includegraphics[width=0.98\linewidth]{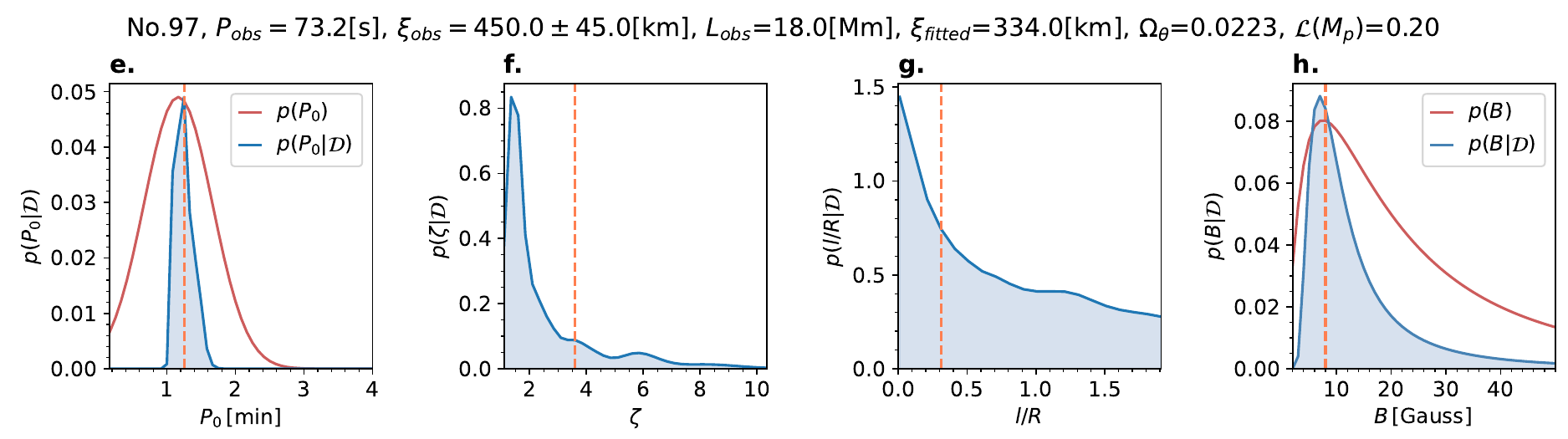}
    \includegraphics[width=0.98\linewidth]{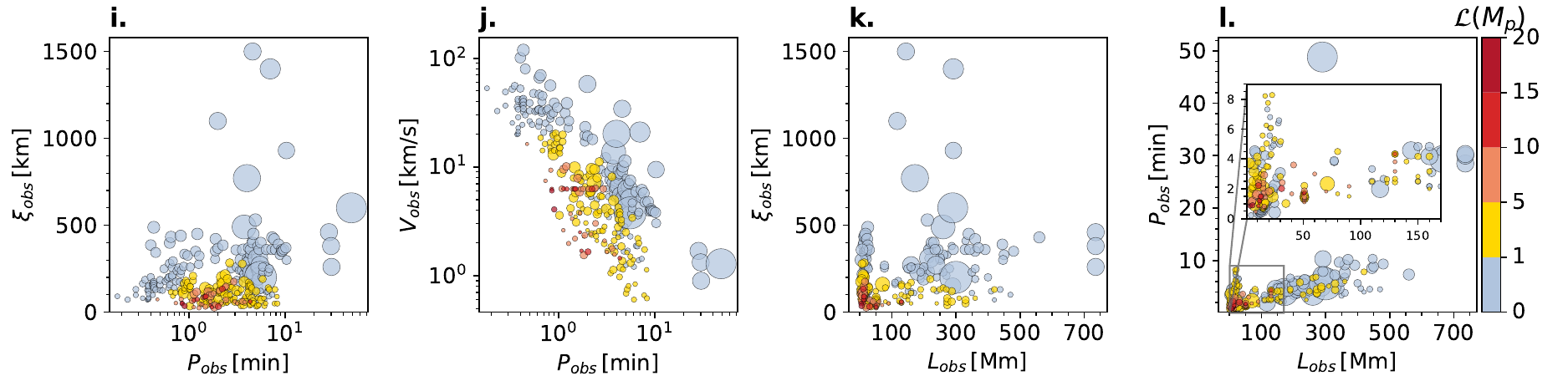}
    \includegraphics[width=0.98\linewidth]{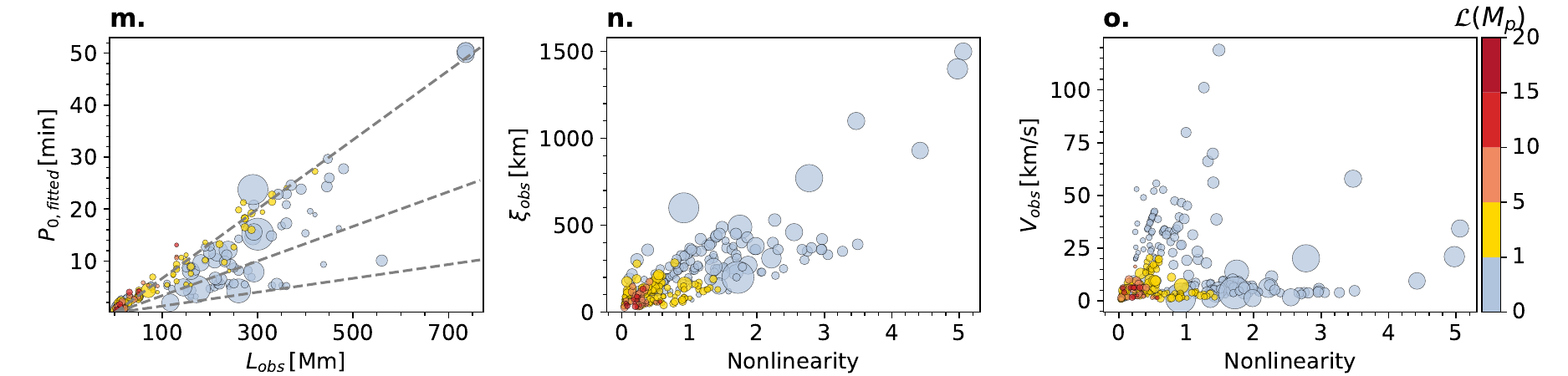}
    \caption{Bayesian inference and model goodness via Bayesian evidence $\mathcal{L}(M_p)$ for 322 observed oscillation events. Top two rows: Example of posteriors for events with high (a--d) and low (e--h) evidence for the p-model-driven model. The red curve in panel (a) is an example prior of $P_0$ ($p(P_0)$) at $B=10$\,G, the whole prior is the superposition of a single prior $P_0$ at different $B$, weighted by the prior of $B$, $p(B)$ (see red curve in panel (h)). $p(P_0)$ is rescaled to the same range as the posterior to allow for a comparison. The vertical lines indicate the value of the parameter at the maximum global marginal likelihood. The bottom two rows: location of events with different $\mathcal{L}(M_p)$ (indicated by different colours) in scatter plots (i--l,n--o) and the best-fitted $P_0$ as a function of $L$ (m). The dashed lines from upper to bottom in panel (m) indicate a kink speed of 500~km~s$^{-1}$, 1000\,km~s$^{-1}$, and 2500\,km~s$^{-1}$, respectively.
    }
    \label{fig:model_agreement}
\end{figure*}

Here, the grid resolution of the four fitted parameters is finer than in Table~\ref{tab:pars} to increase the accuracy of the fitting, with 5\,seconds for $P_0$, 0.25 for $\zeta$, 0.1 for $l/R$, 1\,Gauss for $B$. For short-period oscillations with $P_{\rm{obs}}<100$\,s, a grid spacing of 5\,s in $P_0$ is sufficient to resolve its posterior distribution, see a comprehensive investigation of the influence of resolution in Appendix~\ref{appendix:grid}.
{Moreover, the result depends only weakly on the width of the $P_0$ prior adopted for each value of $B$. For example, for the event shown in Fig.~\ref{fig:model_agreement}a--d, increasing the width from 30\,s to 60, 120 and 180\,s gives $\Omega_\theta = 0.1705$, 0.1712, 0.1711 and 0.1721, and correspondingly $\mathcal{L}(M_p) = 13.62$, 13.66, 13.65 and 13.73. The Occam factor and evidence therefore change by less than 1\%, so the result is essentially independent of the prior width of $P_0$. The Occam factor does not decrease in inverse proportion to the prior width because the prior on $P_0$ is centred on the period expected for each value of $B$. Widening it changes which combinations of $B$ and $P_0$ the prior allows, rather than simply enlarging the prior volume. The posterior volume changes accordingly, so the ratio of posterior to prior volume that defines $\Omega_\theta$ stays nearly the same.}

To assess the predictive performance of the model, we perform posterior predictive checks. For each event, 10000 parameter sets are sampled from the posterior PDF and propagated through the model to get posterior predictive amplitude $\xi_{pp}$. From the samples, we calculate the predictive mean, predictive standard deviation, and the 95\% credible interval. The distribution of posterior predictive samples can further inform the model adequacy: a well-constrained Gaussian-like distribution centred around the observed value $\xi_{\mathrm{obs}}$ suggests no systematic discrepancy between the model prediction and the observations, whereas a skewed shift indicates systematic underprediction or overestimation, respectively.

The analysis is applied to all 322 events in the catalogue. The full catalogue is available online.
For each event, we obtain the posterior distribution of the four {fitted} parameters together with the best-fit {values} $P_{0,\rm{fitted}},\zeta_{\rm{fitted}},(l/R)_{\rm{fitted}}, B_{\rm{fitted}}$ at the location of maximum global joint likelihood. These parameter values are subsequently used to compute the corresponding model amplitude $\xi_{\rm{fitted}}$. 
A direct comparison between $\xi_{\rm{fitted}}$ and $\xi_{\rm{obs}}$ indicates that the p-mode-driven model can reproduce the observed amplitudes for a large fraction of events. Defining a successful recovery as $\xi_{\rm{fitted}}$ agreeing with $\xi_{\rm{obs}}$ within the observational uncertainties, we obtain a success rate of 92.5\% (298 out of 322 events). However, this high recovery rate should be interpreted with caution because the model contains four free parameters and exhibits substantial parameter degeneracies.

The posterior predictive checks provide a more informative assessment of model performance. Only 23 of the 322 events (7\%) exhibit a posterior predictive distribution systematically shifted from the observed value, indicating that the model fails to reproduce these events. For the remaining 93\% of events, the posterior predictive distribution is centred around the observed value, indicating that the model is generally capable of reproducing the observed amplitudes. Nevertheless, the predictive standard deviations typically exceed 100\,km and are often several times greater than the observational uncertainties. This implies that although the model is flexible enough to reproduce the observations, the parameters remain weakly constrained. The broad predictive distributions likely arise from intrinsic parameter degeneracies, as the oscillation amplitude depends inversely on several model parameters, including $L,\zeta$ and $l/R$.

To further quantify the model goodness, we calculated the Bayesian evidence $\mathcal{L}(M_p)$ (see Section~\ref{sec:Bayesian}), where $\mathcal{L}(M_p)>1$ indicates that the improvement in fit of the p-mode-driven model outweighs the penalty for its added complexity, i.e. the model provides a good fit to the data and its complexity is warranted. 
{Here, the likelihood $\mathcal{L}(\theta)$ is a probability density in amplitude, so the numerical values of $\mathcal{L}(\hat\theta)$ and $\mathcal{L}(M_p)$ are unit-dependent. Throughout this work, $\xi$ and its uncertainty are expressed in Mm. To make the criterion $\mathcal{L}(M_p) > 1$ unit-independent, we interpret it as a Bayes factor against a reference model $M_\Delta$, in which the amplitude is uniformly distributed over $[0, \Delta]$, independent of the loop parameters. Since $\mathcal{L}(M_\Delta) = 1/\Delta$, the Bayes factor is $B_{p0} = \mathcal{L}(M_p)/\mathcal{L}(M_\Delta) = \mathcal{L}(M_p)\,\Delta$, which is dimensionless. On the logarithmic scale commonly used to interpret Bayes factors, $B_{p\Delta} > 1$ corresponds to $2\ln B_{p\Delta} > 0$ \citep{1995Kass}. 
We adopt $\Delta = 1$\,Mm, because the amplitudes of decayless kink oscillations are typically well below 1\,Mm \citep[e.g.][]{2015A&A...583A.136A, 2021SSRv..217...73N}. The criterion $\mathcal{L}(M_p) > 1$ (with $\xi$ in Mm) is then equivalent to $B_{p0} > 1$, meaning the p-mode-driven model predicts the observed amplitude better than a model that assumes only that the amplitude is arbitrary within 1\,Mm.}

Fig.~\ref{fig:model_agreement}(a--d) shows the posteriors of $P_0,\zeta,l/R,B$ for a representative event that the p-mode-driven model well describes. This event yields a relatively strong Bayesian evidence of around 13, indicating good model agreement. In contrast, the event shown in Fig.~\ref{fig:model_agreement}(e--h) has substantially lower evidence, around zero, and is therefore less plausibly explained by the p-mode-driven model. 
In total, 153 out of 322 events (47.5\%) give $\mathcal{L}(M_p)>1$, indicative their consistency with the p-mode-driven model. These events have periods between 1 and 10\,min (Fig.~\ref{fig:model_agreement}(i)), typically clustering around 5\,min, amplitudes below 300\,km and consequently lower velocities below 20\,km~s$^{-1}$ (Fig.~\ref{fig:model_agreement}(j)), which are consistent with the forward prediction (Fig.~\ref{fig:marginal_likelihood}). The smaller the amplitude of the oscillation, the stronger the evidence for the model's goodness. 
Most events with $P_{\mathrm{obs}}<1$\,min yield $\mathcal{L}(M_p)< 1$, suggesting that they are unlikely to be driven by p-modes.  

The above conclusion is particularly relevant for short oscillating loops with periods of approximately 5 min, which have previously been interpreted as signatures of p-mode forcing \citep[e.g.][]{2023ApJ...955...73G}.
However, our analysis challenges this interpretation. Among 64 events with $P_{\mathrm{obs}} \in [2,8]$,min and $L<50$\,Mm, only 67.1\% are consistent with the p-mode-driven model according to the criterion $\mathcal{L}(M_p)> 1$, see the blue and yellow or red symbols coexisting in the vertical branch in Fig.~\ref{fig:model_agreement}(l). Specifically, {36} of the 42 events reported by \citet{2025ApJ...979....6S} and {21} out of 31 events reported by \citet{2022ApJ...930...55G} satisfy {this criterion}.
These findings suggest that the p-mode forcing does not provide a consistent explanation for {all} of the short-period oscillating loops. Indeed, there is a possibility that these high-frequency oscillations are artificial due to the undersampling effects \citep{2024A&A...690L...8L}.

Additionally, we compiled statistics for some of the data sources to check how the model goodness depends on the observational sample, see Table~\ref{tab:data_source} in Appendix~\ref{appendix:1}. In terms of the fraction of events with $\mathcal{L}(M_p)> 1$, 38 out of 111 events (34.2\%) observed with Solar Orbiter/EUI in \citet{2023ApJ...944....8L} give $\mathcal{L}(M_p)> 1$. The fraction rises to 80.3\% (53/66) in \citet{2025ApJ...979....6S} using the same dataset, and to 82.1\% (32/39) for their second dataset. For the other samples, $\mathcal{L}(M_p)> 1$ holds for 33 of the 72 events (45.8\%) in \citet{2015A&A...583A.136A} and none of 8 events in \cite{2019ApJ...884L..40A}, all detected with SDO/AIA. It also holds for all events detected by \citet{2022MNRAS.516.5989Z}, but for only 1 of the 6 long-lasting oscillation events in \citet{2022MNRAS.513.1834Z}. The difference between \citet{2023ApJ...944....8L} and \citet{2025ApJ...979....6S} is notable, since both studies analysed the same EUI observation. \citet{2025ApJ...979....6S} determined the loop positions by Gaussian fitting with uncertainties and included only oscillations lasting at least one cycle, which suggests that the fraction of events with $\mathcal{L}(M_p) > 1$ increases with the quality of the measurements. We did not add the events of \citet{2025ApJ...979....6S} to our catalogue, because their first dataset overlaps with that of \citet{2023ApJ...944....8L}. Moreover, these events were not used in compiling the catalogue or in calibrating the driving force, and therefore provide an independent test of the model. If the 111 events of \citet{2023ApJ...944....8L} were replaced by the 105 events of \citet{2025ApJ...979....6S}, the overall fraction of events with $\mathcal{L}(M_p) > 1$ would increase from 47.5\% to 63.3\%. The value of 47.5\% obtained for the full catalogue is likely a lower limit for well-measured oscillations.

Fig.~\ref{fig:model_agreement}(m) shows $P_{0,\rm{fitted}}$ as a function of $L_{\mathrm{obs}}$. Events with $\mathcal{L}(M_p)>1$ approximately follow a line corresponding to a kink speed of $\sim500$\,km~s$^{-1}$, close to the lower bound of the coronal Alfv\'en speed estimates. In contrast, events disfavoured by the p-mode-driven model correspond to kink speeds of up to 2500\,km~s$^{-1}$. Lower phase speeds imply lower Alfv\'en speeds, and therefore smaller magnetic field strengths and/or density contrasts. In other words, the assumed constant driving force can more readily generate the observed oscillation amplitudes in loops with less dense (lower inertia) and weaker magnetic tension.
With the $P_{0,\rm{fitted}}$, the kink speed $C_k = 2L_{\mathrm{obs}}/P_{0,\rm{fitted}}$ and hence the nonlinearity can be estimated as $\frac{V_{\mathrm{obs}}L_{\mathrm{obs}}}{C_kR}=\frac{\pi\xi_{\mathrm{obs}}P_{0,\rm{fitted}}}{P_{\mathrm{obs}}R}${, following \citet{2026ApJ..1000...68Z}. When the oscillation period is close to the natural period, the nonlinearity $\approx \pi\frac{\xi_{obs}}{R}$ and the ratio $\xi_{\rm{obs}}/R$ compares the displacement amplitude with the loop radius. Up to the factor $\pi$, this definition is equivalent to the widely used nonlinearity parameter $\xi_0/R$ for kink waves, where $\xi_0$ is the displacement amplitude \citep{2014SoPh..289.1999R}.}
As expected from this definition, the relation between $\xi_{\mathrm{obs}}$ and nonlinearity exhibits an approximately linear trend (Fig.~\ref{fig:model_agreement}(n)). 
Those events with $\mathcal{L}(M_p)\geq5$ all have nonlinearity smaller than 1, see Fig.~\ref{fig:model_agreement}(n-o), as they have low amplitudes.

\section{Discussion}\label{sec:discussion}

\subsection{Model limitations}
The low-dimensional loop oscillation model constructed in this study involves several simplifications. 
First, we excluded higher-order harmonics of eigenmodes and their potential interaction with the driving frequency. Higher harmonics usually have much smaller, and hence negligible, amplitudes than the fundamental mode. 
While longitudinal density gradients from the chromosphere to the corona can suppress the fundamental mode and amplify higher harmonics \citep{2025A&A...693A.261K}, our setup assumes longitudinal uniformity.
%If there is a sharp gradient of conditions in the longitudinal direction across the chromosphere to the corona, the fundamental mode would be suppressed while higher modes are amplified \citep{2025A&A...693A.261K}. But the loop in our setup is longitudinally uniform. 
Moreover, we focus on the dominant frequency, the driving frequency, which typically has the greatest amplitude among other possible frequencies. This is justified by a recent observational report of coexisting periods, where the 50-min oscillation, which is apparently not an eigenmode, showed an amplitude 3--4 times larger than that of the 5-min eigenmode in the same loop \citep{2025ApJ...993L..35Z}. Consequently, by neglecting the natural frequencies in the steady-state stage, Eq.~(\ref{eq:oscillator}) focuses solely on the driven response. 
If simultaneously driving with multiple periodicities that compose a broadband Gaussian power spectrum, the predicted marginal likelihood map would be a superposition of multiple wedge patterns (similar to Fig.~\ref{fig:marginal_likelihood}(a)) with different peak amplitudes following the Gaussian, leading to a broader wedge-like distribution, where long-period oscillations still have smaller amplitudes. 
Anyway, more realistic effects, such as density and gravity stratification, can be addressed in a follow-up 3D MHD numerical study.

Additionally, the model treats the interaction between linear resonant absorption (RA) and nonlinear turbulence via linear superposition. In reality, these mechanisms may compete or enhance each other \citep{2019FrP.....7...85A}, depending on the amplitude of the loop oscillation and the loop properties. For large-amplitude waves, the RA can be suppressed by turbulence \citep{2025A&A...693A.201S}. In the low-amplitude regime, RA initially dominates because the KHi growth rate is slower than the RA damping rate \citep{2024ApJ...966...68H}. However, KHi eventually develops within the resonant layer due to localised azimuthal amplitude \citep[e.g.][]{2008ApJ...687L.115T,2019FrASS...6...20G,2021SoPh..296..124R}. This instability can destroy the coherent Alfv\'en surfaces needed for RA to occur, suggesting the dominant damping mechanism is time-dependent.  
In the small-amplitude regime, we assume the KHi growth time is sufficiently long to allow RA and KHi-induced turbulence to coexist \citep[e.g.][]{2016ApJ...830L..22A}, justifying a time-averaged linear sum for the total damping.

The efficiency of these damping mechanisms is also sensitive to the inhomogeneous layer thickness ($l/R$). While a thick layer enhances RA and slows {down} KHi development, a thin layer inhibits RA and accelerates KHi \citep{2025A&A...693A.201S}. Although RA can accelerate the development of KHi by creating localised shear \citep{2015ApJ...809...72A}, this effect is not accounted for in the KHi mixing formula \citep{2020ApJ...897L..13H}. Other instabilities, such as the Rayleigh-Taylor instability, are not considered in this study, as their contribution is minor in this context \citep{2018ApJ...856...44A,2019FrP.....7...85A}.

The fact that our p-mode-driven model predicts displacements smaller than the averaged observational value (below 300\,km) does not contradict a series of previous simulations of decayless kink oscillations driven by a mono-periodic driver \citep[e.g.][]{2019A&A...623A..53K,2019FrASS...6...38K}, which report amplitudes ranging from 100 to 1400\,km. This apparent discrepancy arises from a difference in driving amplitude, not from a failure of the damping mechanism. Those simulations adopt a driving velocity of $1-8$\,km~s$^{-1}$ for a fixed loop configuration, whereas our model samples a large parameter space of loop configurations and applies a constant driving force calibrated to reproduce the average observed displacement of 260\,km (Section~\ref{sec:prediction}), with a maximum driving velocity of only 5.5\,km~s$^{-1}$. The smaller displacements we obtain therefore reflect the weaker driving amplitude sampled in our parameter survey, rather than any shortcoming of the underlying physics. To test this directly, we scaled up our driving force by a factor of 13 to reproduce a displacement amplitude of 1\,Mm, comparable to the amplitudes reported in these simulations. This disproportionate scaling, in which a 13-fold increase in driving force yields only a 5-fold increase in amplitude, is expected given the nonlinear nature of the damping, since the dissipation rate grows faster than linearly with displacement and progressively larger driving forces are therefore required to reach higher amplitudes. The resulting energy dissipation, computed using the same nonlinear damping formula \citep{2020ApJ...897L..13H}, agrees with their reported values within 2\%, confirming that the nonlinear damping mechanism itself behaves as expected once the driving amplitude is matched.

\subsection{Reason for higher marginal likelihood at small amplitude}
The model inherently favours amplitudes below 300\,km. This results from our driving force (and consequent normalisation factor $N$), derived from an averaged resonant amplitude of 260.3\,km for a loop with $\zeta=5$ and $L\approx200$\,Mm. Because the amplitude follows a Lorentzian distribution, it drops quickly away from resonance. Furthermore, the inverse proportionality of amplitude to $L$ and $\zeta$ (Eq.~(\ref{eq:amplitude})) causes the predicted values to decay and flatten as these parameters increase. 
Testing with a driving force ten times larger raises the high-probability amplitude peak by a factor of three, but preserves the scaling patterns due to the linear scaling with $N$.

The sharp drop of amplitude from the resonance peak to the off-resonance floor is also caused by that, for the given parameter space, RA damping is generally more efficient than turbulence damping. This holds in the decayless regime where the displacements are smaller than the loop radius ($\xi<R$). To suppress the resonant peak and create a more even amplitude distribution, the nonlinear damping coefficient $\delta_{\mathrm{NL}}$ would need to approach or exceed that of RA. However, $\delta_{\mathrm{NL}}$ is typically minor in the small-amplitude regime since $\delta_{\mathrm{NL}}\propto\xi/R$. Significant nonlinear damping only occurs in particular configurations, such as very thin boundary conditions $l/R\leq 0.1$  \citep{2019MNRAS.482.1143H} or high density contrast \citep{2025A&A...693A.201S}, which represent less than a quarter of our prior parameter space. 
(Whether there is a more efficient nonlinear damping mechanism to suppress the resonant peak requires further study, but it is out of the scope of this work.)
Thus, the predicted distribution, characterised by a broadband resonance peak and a cluster of low amplitudes, is a robust signature of the p-mode driving model, which allows for observational validation. 

We do not treat the driving force $F_d$ as a free parameter for two reasons. 
First, the model predicts the oscillation amplitude, and the predicted amplitude is proportional to $F_d$. A free driving force for each event could rescale any prediction to match the observed amplitude, so the comparison with observations would no longer test the model. Second, we aim to test whether p-modes can drive the observed oscillations. We therefore calibrate a single global value of $F_d$ on the mean amplitude of the catalogue, and distribute the driving over period with a Gaussian centred on 5\,min (Appendix~B), as expected for a p-mode driver. With $F_d$ fitted freely for each event, the driver would keep the 5\,min periodicity but have an arbitrary force, and would no longer represent the p-modes. Since $F_d$ is a single global constant, it sets only the overall amplitude scale, and individual events can still disagree with the model.

\subsection{Model agreement and seismological potential}
 
Bayesian inference with the p-mode-driven model can best fit 92.5\% of the 322 events within the observational uncertainty, but gives a posterior predictive distribution with a large standard deviation. Further evaluation of model goodness using Bayesian evidence as a quantitative measure shows that the p-mode-driven model can well reproduce 47.5\% of the 322 events. {Note that this fraction depends on the choice of $\Delta$, which is related to the reference model uniformly distributed over 0 to $\Delta$ (equivalently $\mathcal{L}(M_p)$). For $\Delta = 0.5$ and 2\,Mm (equivalently $\mathcal{L}(M_p)>2$ and 0.5), it is 32.3\% and 61.5\%, respectively.} 
These events generally align with 1 to 10\,min period range and amplitudes below 300\,km. Conversely, events with periods < 1\,min or >10\,min, and those with amplitudes above 300\,km, are more likely driven by alternative mechanisms. 
Crucially, a successful model fit does not imply exclusivity.
Other driving mechanisms also produce common oscillation properties.  
Furthermore, multiple mechanisms may work in combination. For instance, \citet{2023ApJ...955...73G} demonstrated that p-modes can simultaneously act as a periodic driver and a quasi-steady flow, compared to the 76-s eigenmodes, which trigger self-oscillation. From a statistical perspective, the power-law component, in addition to the broad peaks at 4 and 6\,mHz,  observed in the power spectra of propagating transverse waves \citep{2025ApJ...982..104M} suggests the presence of additional energy sources, which may also drive standing kink oscillations. 
To further determine which model is best supported by the data, further model comparison requires analytic formulae or forward predictions for other possible driving mechanisms \citep[e.g.][]{2016A&A...591L...5N,2021MNRAS.501.3017R}, which will be explored in the future.

If the p-mode-driven model is identified as the best supported driver for a specific subset of loops, it can be applied in MHD seismology to probe unknown parameters such as $P_0,\zeta,l/R,B$ for a given set of observables as shown in Section~\ref{sec:goodness}. Combining this with the differential emission measure technique to fix the density would allow for a highly constrained inference of the inhomogeneous layer thickness $l/R$, providing more insight into the dominant damping processes in loop oscillations
\citep[see e.g.][]{2018ApJ...863..167G,2020FrASS...7...61P}.

\section{Conclusions}
Decayless kink oscillations in solar coronal loops have been routinely detected by SDO/AIA since 2012. Recent high-resolution observations from SolO/EUI triggered interest in short-period oscillations in short loops. With a database of over 300 events, empirical scalings between observables suggest that amplitudes are largely independent of period or length, and hence the velocity amplitude inversely scales with period. The scatter plot between the oscillation period and the loop length forms two linear branches: one grows with length with a gradient of typical kink speed, and the other is virtually vertical in the short-loop regime. The large number of short-period oscillating loops is the result of a selection bias due to the interest in high-frequency oscillations in the context of coronal heating.

This study develops a low-dimensional model for standing, undamped kink oscillations of coronal loops with a radially non-uniform density profile, driven by solar p-modes. In this model, the oscillations are subject to both linear resonant absorption and nonlinear turbulence damping. To sustain the oscillations, damping is balanced by continuous p-mode driving, characterised by a broadband spectrum centred at 5\,min. The driving force is set to be constant and is derived from the average of observed oscillation amplitudes. The solution of the oscillation displacement amplitude is a function of five free parameters: driving period ($P_d$), natural period ($P_0$), loop length $L$, density contrast $\zeta$, and the width of the nonuniform transverse layer $l/R$. {Note that the magnetic field B is not included in the equation, as its effect is manifested in $ P_0$.}
The modelled oscillation amplitude peaks at the resonance ($P_0=P_d$), and its variation as a function of periods follows a Lorentz profile. Simultaneously, the amplitude is inversely proportional to loop length, density contrast, and the width of the transition layer, respectively. Beyond the five parameters, the magnetic field strength is incorporated into the prior PDF for loop length, as it constrains the relationship between the natural frequency and loop geometry.

We applied Bayesian methods for model prediction, parameter inference, and quantitative evaluation of model goodness. This framework is particularly advantageous as it accounts for both the discrepancy between model and data and the inherent uncertainty of model parameters. Specifically, we generated 2D Bayesian marginal likelihood maps to predict the relationship between oscillation amplitude and observables, including natural period, driving period, and loop length.  These maps, computed using broadband driving centred at 5\,min, indicate that p-mode-driven transverse oscillations are statistically most likely to occur within that period interval, with the amplitude versus driving period distribution displaying a localised dome shape. 
Generally, loops with natural frequency close to the broadband driving frequency exhibit greater amplitude due to resonance, while those far from resonance result in negligible amplitudes.
The predicted amplitude as a function of $P_0$ shows a wedge-shaped distribution centred near 5\,min, characterised by a sharp gradient for $P_0<5$\,min and a tadpole-like tail extending towards long periods ($P_0>6$\,min). Similarly, the marginal likelihood on the plane of amplitude versus loop length forms an asymmetric triangle, with peak probability at $L=100-200$\,Mm, and $\xi<30$\,km. The probability interval for $\xi$ decays rapidly towards shorter lengths, and gradually shrinks for longer lengths. 
These predicted scaling patterns provide a robust basis for qualitative comparison with observations and subsequent model validation.

To check if the observed loop oscillations can be explained by a p-mode driver, we fitted 322 events, each with three observables including period, amplitude and loop length, using Bayesian inversion to obtain the posterior probability and calculated posterior predictive checks as a measure of model performance. Among the observed events, 93\% of the observed amplitudes can be reproduced, but the inferred parameters are generally weakly constrained. 
Further evaluation used the Bayesian evidence $\mathcal{L}(M_p)$ to assess whether the p-mode-driven model is a reasonably good fit.  
The event with evidence stronger than 1 means the p-mode-driven model is in good agreement with the data. Our results show that 47.5\% events yield $\mathcal{L}(M_p)>1$. These events generally exhibit displacement amplitudes below 300\,km and periods within 1--10\,min. A lower amplitude correlates with stronger Bayesian evidence. Furthermore, events with $\mathcal{L}(M_p)\geq 5$ consistently fall within the linear regime (nonlinearity index $<1$). 
While previous studies claimed that the high-frequency branch and 2-8\,min cluster are p-mode-driven, our statistical analysis shows that for events with periods of 2-8\,min and short lengths below 50\,Mm, only 67.1\% support the model. Notably, for periods shorter than 1\,min, only 20 out of 81 events are well reproduced by the model. 

In conclusion, while p-modes are a viable driver for a portion of the decayless kink oscillations, they cannot be the dominant explanation for the full population of decayless regimes. 
To further explore the driving mechanism of decayless kink oscillations, future work involves a Bayesian model comparison among competing driving models and a dedicated parameter study using MHD simulations to validate the results presented here.

\section*{Data Availability}
The catalogue of the observed decayless kink oscillations, including observables and Bayesian analysis results, is available in Zenodo: \url{https://zenodo.org/records/24678192}.

\begin{acknowledgements}
      S.Z. acknowledges support by an FWO (Fonds voor Wetenschappelijk Onderzoek -- Vlaanderen) postdoctoral fellowship (1203225N) and the Latvian Science Council Grant lzp-2024/1-0023. I.A. acknowledges financial support from the Agencia Estatal de Investigaci\'on (AEI) through the Severo Ochoa Centre of Excellence accreditation awarded to the Instituto de Astrof\'{\i}sica de Canarias, grant CEX2025-001609-S and by project PID2024-156538NB-I00, funded by MCIN/AEI/10.13039/501100011033 and by ``ERDF A way of making Europe". TVD received financial support from the Flemish Government under the long-term structural Methusalem funding program, project SOUL: Stellar evolution in full glory, grant METH/24/012 at KU Leuven. The research that led to these results was subsidised by the Belgian Federal Science Policy Office through the contract B2/223/P1/CLOSE-UP. It is also part of the DynaSun project and has thus received funding under the Horizon Europe programme of the European Union under grant agreement (no. 101131534). Views and opinions expressed are however those of the author(s) only and do not necessarily reflect those of the European Union and therefore the European Union cannot be held responsible for them.
\end{acknowledgements}

\bibliographystyle{aa}
\bibliography{aa62877-26}{}

\begin{appendix}
\nolinenumbers

\section{Three unpublished decayless oscillation events} \label{appendix:osci}

{This section shows the three unpublished events mentioned in Section~\ref{sec:obs}. 
On February 6th 2024 from 12:00~UT to 17:00~UT, AIA/SDO in the 171\,\AA\ channel detected kink oscillations in several high-contrast coronal loops near the active region (AR) 13571 situated near the disk centre.
In the ROI, two sets of loops exhibit oscillations: one of a shorter loop length of about 223~Mm, and the other with a longer length of 290~Mm (indicated by the dotted curve) and a lifetime of more than 2 days, surviving from 5 to 8 February. The oscillations in the latter sets are reported in \citet{2025ApJ...993L..35Z}.
The low-amplitude oscillations are revealed with the help of the MM technique.} 

\begin{figure*}[ht!]
    \centering
    \includegraphics[width=17cm]{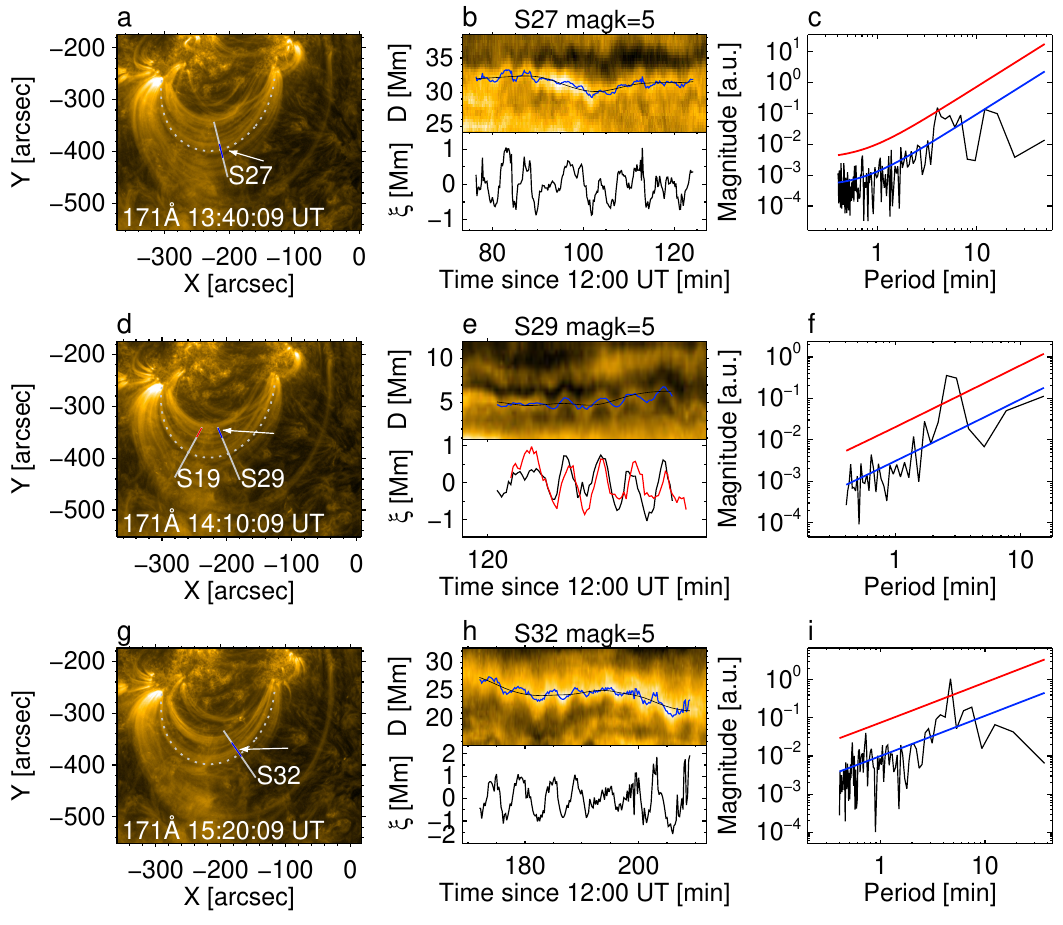}
    \caption{
    {Three decayless kink oscillations in loops in the core of AR~13571 detected by SDO/AIA in 171\,\AA\ from 12:00\,UT to 16:00 UT. Panels (a), (d) and (g): AIA 171\,\AA\ images showing the oscillating loops at selected times. The white arrows point out the threads that exhibit decayless oscillations. White slits across the loops denote the cut to make time--distance maps. The coloured cuts highlight where the oscillatory signals appear, as shown in panels (b), (e) and (h). The black curves indicate the signal trends determined by the last EMD mode (see Methods in \citet{2025ApJ...993L..35Z}). The detrended signals and their Fourier power spectra are shown in panels (c), (f) and (i). The blue lines are the best-fitting power-law functions, and the red lines are the 95\% significance level. Here, \lq\lq D\rq\rq\ stands for distance from the start of the white slit and \lq\lq a.u.\rq\rq\ means arbitrary units.}
    }
    \label{fig:loop_osci}
\end{figure*}

In Figure~\ref{fig:loop_osci}a, d and g, three representative oscillating threads are denoted by the arrows, they have a projected length (on the plane-of-sky) of 217~Mm, 162~Mm and 211~Mm, respectively, slightly shorter than the length of the white dotted spline (223~Mm). Note that some of them consist of several threads and we treat them as an entirety. Their oscillatory patterns are revealed in the time--distance plots made from the white slits labelled in panels a--c. Here the magnification factor is 5. We extract and display the signals in panels b, e, and h, showing no systematic decay or growth. Fourier analysis of the oscillation time series (see the power spectra in panels c, f, and i) yields periods of $4.0\pm0.2$~min, $3.2\pm2.0$~min ($3.1\pm0.6$~min for the red curve in S19), and $4.9\pm0.5$~min, respectively. Their original amplitudes are 0.31~Mm, 0.26~Mm (0.22~Mm), and 0.53~Mm, respectively. 

Looking at time--distance maps of different slits situated at different loop segments, the oscillations are almost in phase by visual inspection. Hence, they are standing waves. Carefully check the oscillations revealed in time--distance maps of S19 and S29, see panel e, the signals (black vs red) are highly correlated, with a Pearson cross-correlation coefficient of 0.91 at the time lag of -12~s. Assuming this 3.2-min kink oscillation is propagating from S29 to S19 with a distance of 48.3~Mm in 12~s, its propagation speed is 4024.2~km/s, which exceeds the typical upper bound of Alfv\'en speed (3000~km/s) in the corona. In addition, the time lag equals the time cadence, which could be cancelled by the error. Therefore, this 12-s time lag could be caused by the noise, and the detected kink oscillations are more likely to be in a standing mode, rather than propagating. If taken as fundamental harmonic, the three kink oscillations in shorter loops have phase speeds of 1808~km/s, 1688~km/s, and 1435~km/s, respectively, which are consistent with the previous studies of decayless kink oscillations \citep{2015A&A...583A.136A}.

\section{Results with Gaussian driving force}\label{appendix:1}

\begin{figure*}[ht!]
    \centering
    \includegraphics[width=17cm]{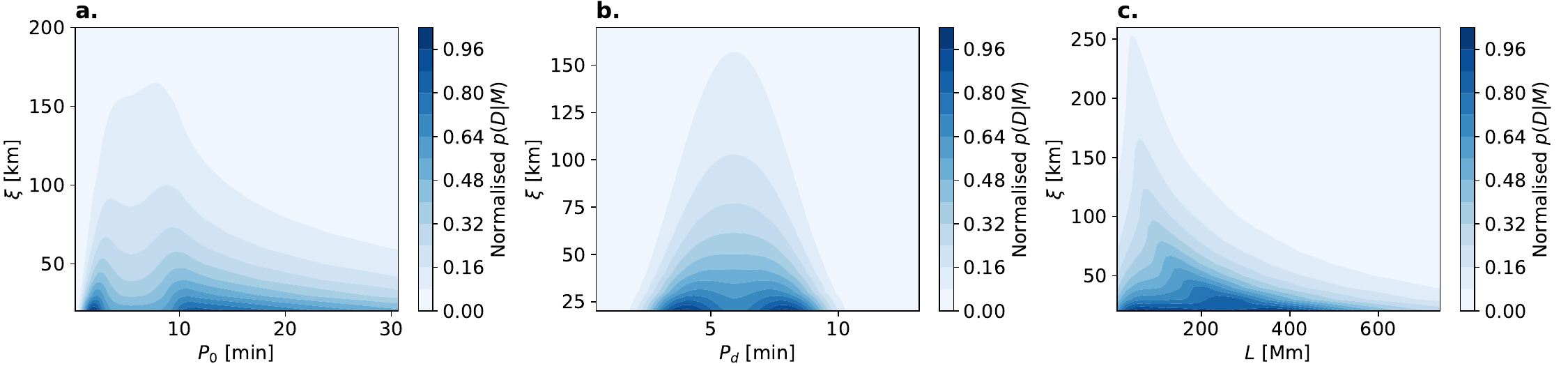}
    \caption{Similar to Fig.~\ref{fig:marginal_likelihood} but for the case with uniform prior of $P_d$ and Gaussian prior of $F_d$. 
    }
    \label{fig:marginal_likelihood-GaussianFd}
\end{figure*}

The broadband p-modes, whose power spectrum is a Gaussian, can be achieved by (i) a Gaussian prior on $P_d$ and a constant $F_d$, or (ii) a uniform prior on $P_d$ and $F_d$ being a Gaussian as a function of $P_d$. The resulting marginal likelihood maps for the latter one, as shown in Fig.~\ref{fig:marginal_likelihood-GaussianFd}, are similar to those of the former one (Fig.~\ref{fig:marginal_likelihood}) in terms of the general pattern.
However, the Bayesian inversion with Gaussian driving force for the observed events yields a systematically smaller percentage of events supporting the p-mode-driven model. In total, 96 events out of 322 events (29.8\%) in the catalogue and 58 of 105 events in \citet{2025ApJ...979....6S} give $\mathcal{L}(M_p)>1$. The percentage of events satisfying the p-modes-driven model from each data source drops, see Table~\ref{tab:data_source}, for example, from 45.8\% to 22.2\% for events in \citet{2015A&A...583A.136A}.

\begin{figure*}[ht!]
    \centering
    \includegraphics[width=17 cm]{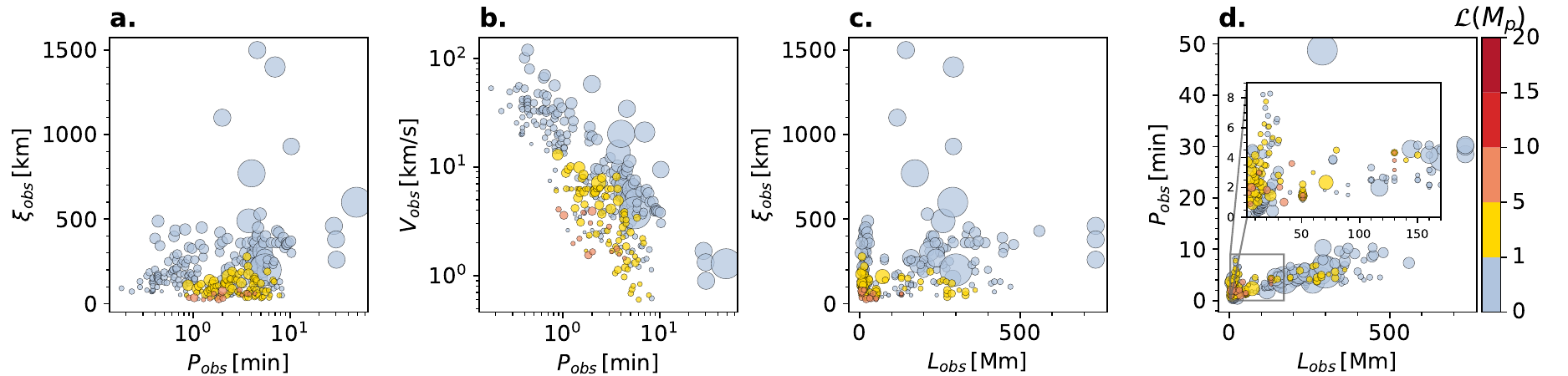}
    \includegraphics[width=17 cm]{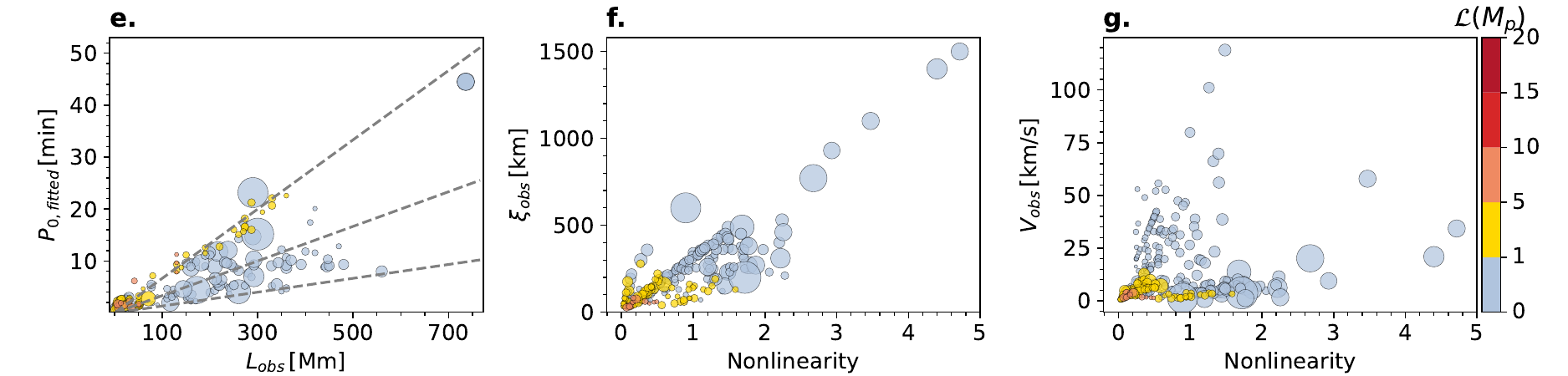}
    \caption{Similar to Fig.~\ref{fig:model_agreement}(i--o) but for the case with uniform prior of $P_d$ and Gaussian prior of $F_d$.} 
    \label{fig:inversion-GaussianFd}
\end{figure*}

\begin{table*}[htbp]
    \caption{Fraction of oscillations events with $\mathcal{L}(M_p)>1$ for each data source for Bayesian inversion with $F_d$ being constant and with Gaussian prior. 
    }
    \label{tab:data_source}
    \centering
    \begin{tabular}{lcccccc}
    \hline
     \multirow{2}{8em}{Data source} & \multirow{2}{5em}{Instruments} & \multirow{2}{1em}{$N$}& \multicolumn{2}{c}{Constant $F_d$} & \multicolumn{2}{c}{Gaussian $F_d$} \\
     \cline{4-7}
      &    &  & $N(\mathcal{L}(M_p)>1)$ & Fraction & $N(\mathcal{L}(M_p)>1)$ & Fraction \\ 
    \hline
    {\citet{2013A&A...560A.107A}} &  AIA & 4   &   0  &  0.0\% &   0  &  0.0\% \\
    {\citet{2015A&A...583A.136A}} &  AIA & 72   &  33  &   45.8\% &   16  & 22.2\% \\
    \citet{2019ApJ...884L..40A}   & AIA   &    8   &   0   &   0.0 &   0  &  0.0\%  \\
    \citet{2025ApJ...991L..55D}    & AIA      &     2  &    0   &   0.0\% & 0 & 0.0\%  \\
     \citet{2018ApJ...854L...5D}    & AIA   &     2   &   0   &   0.0\% &  0 & 0.0\% \\
\citet{2022ApJ...930...55G}   & AIA &    31   &  20   &  64.5\%  &   18  &  58.1\%\\
\citet{2022RAA....22k5012G}    & AIA   &    4   &   4   & 100\%  &   1  &  25.0\%\\
\cite{2023ApJ...944....8L}   &  AIA & 111  &   38  &   34.2\% &  13 & 11.7\%  \\
   {\citet{2021A&A...652L...3M}}  & AIA   &   10   &   7  &   70.0\% & 7 &  70.0\%\\
{\citet{2022A&A...666L...2M}}  & EUI \& AIA   &   1   &   0  &    0.0\% &  0 & 0.0\% \\
Appendix~\ref{appendix:osci}   &AIA   &  3    &  0   &   0.0\%  &   0  &  0.0\%  \\
   {\citet{2013A&A...552A..57N}}  & AIA &   2   &   0   &   0.0\%  &   0  &  0.0\%  \\
   \citet{2023ApJ...946...36P}    & EUI  &  2    &  0   &  0.0\% &   0  &  0.0\% \\
  {\citet{2024A&A...685A..36S}}   & EUI  &  42   &  36  &   85.7\% &  30  &  71.4\% \\
    \citet{2025ApJ...979....6S} & EUI & 105 & 85 &  81.0\% & 58 & 55.2\% \\
    \citet{2012ApJ...751L..27W}  & AIA  &    2   &   0   &   0.0\% &   0  &  0.0\% \\
    \citet{2022MNRAS.513.1834Z} & AIA &  6   &   1   &  16.7\% & 1 & 16.7\% \\
    \citet{2022MNRAS.516.5989Z} & EUI\&AIA & 14   &  14   & 100\% & 10 & 71.4\%\\
    \cite{2023NatCo..14.5298Z}  &EUI \& AIA &   1   &   0   &   0.0\% &   0  &  0.0\% \\
    \citet{2023NatSR..1312963Z}  & AIA   &   3   &   0   &   0.0\% & 0 & 0.0\% \\
\cite{2025ApJ...991..208Z}  & AIA  &   2   &   0   &   0.0\% & 0 & 0.0\%  \\
\hline Total & & 427 & 238 & 55.7\% & 154 & 36.1\% \\
\hline
    \end{tabular}
    \tablefoot{The total number of 427 is the sum of 322 in the catalogue and 105 in \citet{2025ApJ...979....6S}. $N$ stands for the number of events, and $N(\mathcal{L}(M_p)>1)$ stands for the number of events with $\mathcal{L}(M_p)>1$.}
\end{table*}

\section{The influence of grid resolution}\label{appendix:grid}

A parameter grid that is too coarse relative to the likelihood width can bias the results of the Bayesian inversion. This concern applies mainly to the oscillation period $P_0$. Its prior spans a wide range, from 10\,s to 3050\,s, so a uniform grid spacing across this range is too coarse for the shortest periods. For detected periods of only about 10\,s, a spacing of 5\,s is a large fraction of the period itself, and the grid may miss the narrow likelihood peak around the best-fitting $P_0$. The other parameters have much narrower prior ranges, which a fixed grid samples well. For example, a spacing of 0.25 for the density contrast $\rho \in [1.1, 10.5]$, and a spacing of 0.1 for the inhomogeneity length $l/R \in [0, 2]$, are sufficient to sample their posterior distribution. We therefore tested the effect of grid resolution only for $P_0$, and only for the events where it should be strongest. We repeated the analysis of the 120 events in the catalogue with oscillation periods shorter than 100\,s, reducing the grid spacing from $\Delta P_0 = 5$\,s to 1\,s and keeping all other settings unchanged.

\begin{figure*}[ht!]
    \centering
    \includegraphics[width=17cm]{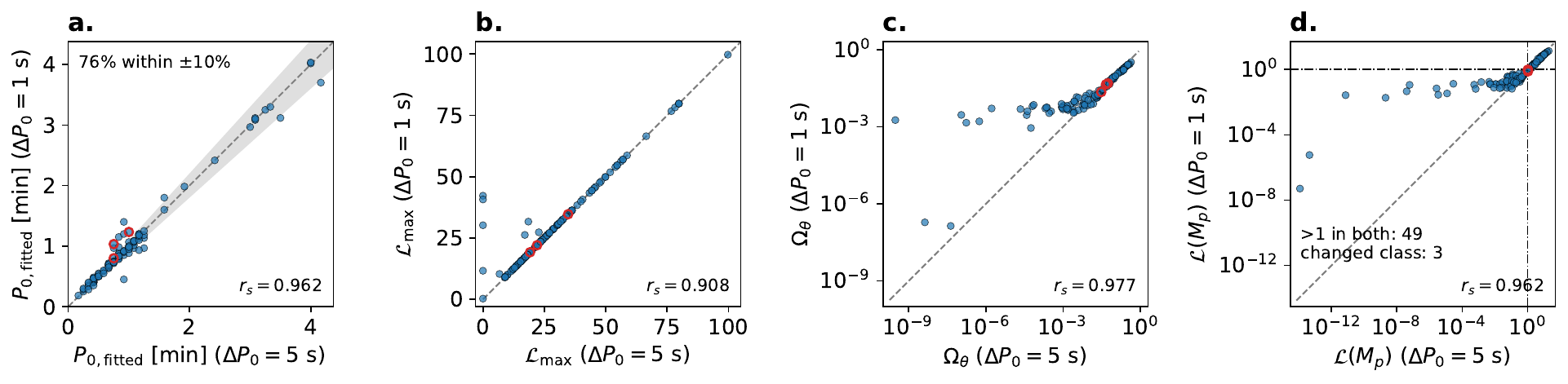}
    \caption{
    Comparison of the results obtained with grid spacings in the oscillation period of $\Delta P_0 = 5$\,s (horizontal axes) and 1\,s (vertical axes) for 120 events whose period is shorter than 100\,s: (a) the best-fitting period $P_{0,\mathrm{fitted}}$, (b) the maximum likelihood $\mathcal{L}_{\max}$, (c) the Occam factor $\Omega_\theta$, and (d) the Bayesian evidence $\mathcal{L}(M_p)$. The dashed line marks the one-to-one relation, and the grey band in panel (a) shows a $\pm10\%$ deviation from it. The Spearman rank correlation coefficient $r_s$ between the two sets of values is given at the lower right of each panel. Points well away from the one-to-one line in panels (b)--(d) are events whose likelihood peak in $P_0$ is narrower than the 5\,s grid step. In panel (d), the dash-dotted lines mark $\mathcal{L}(M_p) = 1$. Red circles mark the three events (No.~47, 78 and 91) that have $\mathcal{L}(M_p) > 1$ at $\Delta P_0 = 5$\,s but $\mathcal{L}(M_p) < 1$ at $\Delta P_0 = 1$\,s. red circles: events with $\mathcal{L}(M_p) > 1$ at 5\,s and < 1 at 1\,s.
    }
    \label{fig:resolution_test}
\end{figure*}

Figure~\ref{fig:resolution_test} compares the best-fitting period $P_{0,\mathrm{fitted}}$, the maximum likelihood $\mathcal{L}_{\max}$, the Occam factor $\Omega_\theta$ and the Bayesian evidence $\mathcal{L}(M_p)$ obtained with the two grid spacings. To quantify the agreement, we calculated Spearman’s rank correlation coefficient $r_s$ between the two sets of values for each parameter. This gives $r_s = 0.96$ for $P_{0,\mathrm{fitted}}$, 0.91 for $\mathcal{L}_{\max}$, 0.98 for $\Omega_\theta$ and 0.96 for $\mathcal{L}(M_p)$. In all four cases, the probability that a correlation this strong would arise if the two sets were unrelated is below $10^{-45}$. The fitted periods agree to within 10\% for 76\% of the events (Figure~\ref{fig:resolution_test}a), and the remaining differences are comparable to the 5 s grid step. The lower coefficient for $\mathcal{L}_{\max}$ has two causes. For well-fitted events, $\mathcal{L}_{\max}$ saturates at $1/(\sqrt{2\pi}\sigma_A)$, so many events have nearly the same value, and their ranks are sensitive to small differences. In addition, the outliers described below affect it.

For most events, the two grids give values that lie on the one-to-one relation. A small number of events (18) lie well above it in Figure~\ref{fig:resolution_test}b--d: with $\Delta P_0 = 5$\,s, they have much smaller $\mathcal{L}_{\max}$, $\Omega_\theta$ and $\mathcal{L}(M_p)$ than with 1\,s. (In panel b, they are close to 0 at 5\,s, but $10-40$ at 1\,s). These are events whose likelihood peak in $P_0$ is narrower than the 5\,s grid step, so the coarser grid misses it, and the finer grid resolves it. Refining the grid changes the classification of only a few events. Of the 52 events with $\mathcal{L}(M_p) > 1$ at $\Delta P_0 = 5$\,s, 49 remain above unity at 1 s. The other three (events No.\,47, 78 and 91, highlighted by red circles) have $\mathcal{L}(M_p) = 1.05$, 1.02 and 1.06 at 5\,s, and fall to 0.77, 0.97 and 0.93 at 1\,s. All three lie close to the threshold at both resolutions, so the change reflects the uncertainty in the evidence near $\mathcal{L}(M_p) = 1$, not a systematic effect of the grid spacing. The fraction of these events with $\mathcal{L}(M_p) > 1$ therefore changes only from 43.3\% (52/120) to 40.8\% (49/120), and our conclusions are unaffected.

\FloatBarrier 
\clearpage

\end{appendix}
\end{document}